\documentclass[twocolumn,trackchanges]{aastex701}
\usepackage{amsmath}  
\usepackage{bm}       

\usepackage{hyperref}
\usepackage{cleveref}

\begin{document}

\title{The efficiency of energy release in super-Eddington accretion flows}

\author[0000-0002-2419-9590, sname='Yang']{Xiao-Hong Yang}
\affiliation{Department of Physics and Chongqing Key Laboratory for Strongly Coupled Physics, Chongqing University, Chongqing 400044, People's Republic of China}

\email[show]{yangxh@cqu.edu.cn}

\author[sname='You']{Zhe-hong You}
\affiliation{Department of Physics and Chongqing Key Laboratory for Strongly Coupled Physics, Chongqing University, Chongqing 400044, People's Republic of China}
\email{}

\author[0000-0002-0427-520X, sname='Bu']{De-Fu Bu}
\affiliation{Shanghai Key Lab for Astrophysics, Shanghai Normal University, 100 Guilin Road, Shanghai 200234, China}
\email[show]{dfbu@shnu.edu.cn}

\correspondingauthor{Xiao-hong Yang and De-Fu Bu}


\begin{abstract}

The slim-disk model predicts that the luminosity of super-Eddington accretion flows scales logarithmically with the black hole (BH) accretion rate, serving as a critical diagnostic for their properties. Previous numerical simulations have primarily examined this relationship for BH accretion rates below $2\times10^2$ times the Eddington accretion rate ($\dot{M}_{\rm Edd}$). We perform numerical simulations of radiation hydrodynamics to investigate the accretion flows with accretion rates ranging from $\sim 40$ to $\sim2 \times 10^4\, \dot{M}_{\rm Edd}$. Our results show that the slim-disk model underestimates both radiative luminosity and radiative efficiency when the BH accretion rate exceeds $\sim4 \times 10^3\, \dot{M}_{\rm Edd}$. This deviation is attributed to the growing significance of the photon-trapping effect within the winds. This effect is not accounted for in the slim-disk model. Additionally, we find that at larger radii, the energy flux in the winds transitions from being radiation-energy-dominated to kinetic-energy-dominated as the accretion rate increases. At high accretion rates ($>260\dot{M}_{\rm Edd}$), the total energy release efficiency (including both released radiative and kinetic energies) approaches a constant value of $\sim3 \times 10^{-3}$, far above the efficiency predicted by the slim disk model. It should be emphasized that, given the limitations of the model, our quantitative results should be regarded as indicative rather than definitive. The inclusion of magnetic fields, general relativistic effects, a more sophisticated treatment of radiation, and other factors could alter these quantitative results. However, our results are valuable for investigating the feedback mechanisms of BHs on their surrounding environments.

\end{abstract}



\section{Introduction} 

Many significant astrophysical objects, such as narrow-line Seyfert 1 galaxies, luminous quasars, and ultraluminous X-ray sources (ULXs), are believed to exhibit super-Eddington accretion rates that are best described by super-Eddington accretion flows \citep{Mineshige2000, Watarai2001,Begelman2002,Wang1999,Chen2004,Gu2012,Wang2013,Walton2022,Cao2022,Jiao2023,King2023}. Additionally, it is generally believed that super-Eddington accretion occurs not only in tidal disruption events (TDEs) involving BHs \citep{Curd2019, Bu2022}, but also during specific phases of the growth of supermassive BHs \citep{Begelman2006,Madau2014,Li2019,Toyouchi2021,Sassano2023}. A vertically integrated one-dimensional model, known as the slim disk model, has been developed to describe super-Eddington accretion flows \citep{Abramowicz1988}. This model predicts that luminosity is proportional to the logarithm of the BH accretion rate \citep{Watarai2001}. The relationship between luminosity (or radiative efficiency) and the BH accretion rate ($\dot{M}_{\rm bh}$) is a critical indicator of the properties of accretion flows. The relationship predicted by the slim disk model is worthy of further investigation.

It is difficult for the slim disk theory to accurately capture inherently two-dimensional effects, such as outflows (or winds) and photon trapping. In super-Eddington accretion flows, radiation-driven anisotropic outflows arise, leading to anisotropic radiation emission. Additionally, in super-Eddington accretion flows, radiation and matter are highly coupled, making photon trapping particularly significant. This effect is present not only within the inflows but also within the outflows associated with super-Eddington accretion \citep{Hu2022,Jiao2023}. In the slim disk theory, the radiative flux at the disk surface is then determined based on the equatorial temperature, applying radiative diffusion theory. This approach is valid only when the radiative diffusion timescale is shorter than the accretion timescale. In other words, the slim disk theory does not rigorously account for the photon-trapping effect. Consequently, the slim disk model generally overestimates the luminosity of the accretion disk and radiative efficiency. This limitation arises because the slim disk model neglects the time delay between the generation of radiative energy in the disk's interior and its eventual emission at the surface. That is, for the photons generated at different depths within the accretion disk, their trapping radii differ. For example, radiation produced near the disk surface is not trapped by the accretion flows. Therefore, the photon-trapping effect is a two-dimensional phenomenon. In \cite{Ohsuga2002}, they used a simplified model to more carefully consider the photon-trapping effect and calculated the luminosity by solving the radiative transfer equation. When the photon-trapping effect is more carefully accounted for, the luminosity of the accretion disk is lower than the predictions of the slim disk theory. \cite{Ohsuga2005} checked this result using numerical simulations of radiation hydrodynamics (RHD). The simulation results are consistent with the predictions of the simplified model developed by \cite{Ohsuga2002} for the BH accretion rate $\dot{M}_{\text{bh}} < \sim10^2\, \dot{M}_{\text{Edd}}$, where the Eddington accretion rate $\dot{M}_{\text{Edd}} = 10\, L_{\rm Edd}/c^2$, $L_{\rm Edd}$ is the Eddington luminosity, and $c$ is the speed of light. \cite{Jiang2014} implemented radiation magnetohydrodynamical (RMHD) simulations of super-Eddington accretion flows with $\dot{M}_{\text{bh}}=22\, \dot{M}_{\text{Edd}}$. Their results demonstrated that vertical advection of radiation, driven by magnetic buoyancy, transports energy more efficiently than photon diffusion, resulting in a radiative efficiency higher than that predicted by the slim disk theory. \cite{Sadowski2014} and \cite{Zhang2025} performed general relativistic RMHD (GRRMHD) simulations of super-Eddington accretion flows with  $\dot{M}_{\text{bh}} \leq 200\, \dot{M}_{\text{Edd}}$. Their results indicate that the radiative efficiency is lower than that predicted by slim disk theory.

Previous studies of super-Eddington accretion flows have primarily focused on the regime where $\dot{M}_{\text{bh}} < 2\times 10^2 \dot{M}_{\text{Edd}}$. To date, there has been little to no research on cases where $\dot{M}_{\text{bh}} > 2\times 10^2 \dot{M}_{\text{Edd}}$. Their radiative efficiency is worthy of further investigation for evaluating the predictions of slim disk theory. In high-mass X-ray binaries, thermal-timescale mass transfer is initiated when the massive secondary star evolves into the Hertzsprung Gap in a system containing a compact object \citep{King2001}. During thermal-timescale mass transfer, mass transfer rates can reach $10^{-3}\, M_{\odot}\,\text{yr}^{-1}$ for $\sim10^4$ years \citep{Wiktorowicz2015}. These rates correspond to roughly $\sim4 \times 10^{3}\,\dot{M}_{\rm Edd}$ for a BH with a mass of $10\, M_{\odot}$. In a wide range of binary parameters, mass transfer rates also reach $\sim10^3\dot{M}_{\rm Edd}$ for $10^5$ years  \citep{Pavlovskii2017}. In the TDEs involving Population III (Pop III) stars, the mass fallback rate of stellar debris can reach $\sim10^{5-6}\, \dot{M}_{\rm Edd}$, while the peak BH accretion rate may attain values up to $\sim 5.9 \times 10^4\, \dot{M}_{\rm Edd}$ \citep{Sheng2026}. \citet{Graham2020S190521g} reported an optical flare as a candidate electromagnetic counterpart to the binary BH merger GW190521. They interpreted the flare as emission arising from Bondi--Hoyle--Lyttleton (BHL) accretion onto the remnant BH embedded in an AGN disk, with $\dot{M}_{\rm BHL}\sim 2\times10^{5}\,\dot{M}_{\rm Edd}$ and $L_{\rm BHL}\sim 2\times10^{5}\,L_{\rm Edd}$.

In this study, we employ RHD simulations to investigate super-Eddington accretion flows with $ \dot{M}_{\text{bh}} > 10^2 \dot{M}_{\text{Edd}} $. Our motivation is to assess the validity of predictions made by slim disk theory under these extreme accretion conditions. The structure of this paper is as follows: In Section 2, we describe models and numerical methods. In Section 3, we present our results. We summarize and discuss our results in Sections 4 and 5.  

\section{Models and numerical methods}
\subsection{Basic equations and assumptions} \label{sec:Eqations}

In this study, we assume that the gas is in local thermal equilibrium and employ the flux-limited diffusion (FLD) approximation to treat the zeroth moments of the specific radiation intensity \citep{Levermore1981}. In the frame comoving with the fluid, the frequency-integration RHD equations are given by:

\begin{equation}
\frac{\partial\rho}{\partial t} + \nabla \cdot (\rho \bm{u}) = 0,
\label{cont}
\end{equation}

\begin{equation}
\frac{\partial (\rho {\bm{u}})}{\partial t}+\nabla\cdot(\rho{\bm{uu}}+p)=\frac{\chi}{c}{\bm {F}}-\rho\nabla\psi  +\nabla \cdot{\bm {T}},
\label{monentum}
\end{equation}

\begin{equation}
\frac{\partial e}{\partial t}+\nabla\cdot(e{\bm {u}})+p\nabla\cdot{\bm {u}}=c(\kappa_{\rm E}E_{\rm r}-\kappa_{\rm P}B)+{\bm {T}}^{2}/\eta,
\label{energyEquation}
\end{equation}

\begin{equation}
\frac{\partial E}{\partial t}+\nabla\cdot(E{\bm {u}})=-\nabla\cdot{\bm {F}} -\nabla{\bm {u}}:{\bm {P}}- c(\kappa_{\rm E}E-\kappa_{\rm P}B).
\label{RadenergyEquation}
\end{equation}
Here, $\rho$, ${\bm {u}}$, $p$, and $e$ are the gas density, velocity, pressure, and internal energy density, respectively. $E$, ${\bm {F}}$, and ${\bm {P}}$ are the radiation energy density, the radiation flux, and the radiation stress tensor, respectively. ${\bm {T}}$ and $\eta$ are the anomalous stress tensor and the dynamical viscosity coefficient, respectively. $c$ is the speed of light, $B$ is the energy density of the blackbody radation, and $\psi$ is the gravitational potential. $\kappa_{\rm P}$ and $\kappa_{\rm E}$ are the Planck-mean and energy-mean opacities, respectively. Here, we simply assume $\kappa_{\rm E}=\kappa_{\rm P}$. $\chi$ ($=\kappa_{\rm s}+\kappa_{\rm P}$) is the total opacity, including the absorption opacity ($\kappa_{\rm P}$) and the scattering opacity ($\kappa_{\rm s}$).

In the FLD approximation, the radiation flux (${\bm {F}}$) is proportional to the gradient of the radiation energy density, i.e. ${\bm {F}}=-\frac{c \lambda}{\chi}\nabla E$, where $\lambda$ is the flux limiter. Here, the flux limiter is given by $\lambda=\frac{2+{\cal R}}{6+3{\cal R}+{\cal R}^{2}}$, using the dimensional quantity ${\cal R}=|\nabla E|/(\chi E)$. Using the Eddington tensor (${\bm { f}}$), the radiation pressure tensor is expressed as ${\bm { P}}={\bm { f}} E$. The Eddington tensor reads ${\bm { f}}=\frac{1}{2}(1-f){\bm {I}}+\frac{1}{2}(3f-1){\bm {n}}{\bm {n}}$, where ${\bm {n}}=\nabla E/|\nabla E|$, ${\bm {I}}$ is the unit tensor, and the Eddington factor $f=\lambda+\lambda^2{\cal R}^2$, respectively.

For mimicing the general relativistic effects, we adopt the pseudo-Newtonian potential $\psi=-\frac{GM_{\rm bh}}{r-r_{\rm s}}$ \citep{Paczynski1980}, where $G$, $M_{\rm bh}$, $r_{\rm s}$, and $r$ are the gravitational constant, the mass of the BH, the Schwarzschild radius ($2GM_{\rm bh}/c^2$), the distance to the central BH, respectively. For the anomalous stress tensor in Equations \ref{monentum} and \ref{energyEquation}, we assume that only the $r\phi$-component is nonzero and the $r\phi$-component is given by
\begin{equation}
T_{r\phi}=\eta r\frac{\partial}{\partial r}(\frac{u_{\phi}}{r}).
\end{equation}
The dynamical viscosity coefficient is defined as $\eta=\alpha(p+\lambda E)/\Omega_{\rm K}$, where $\alpha$ is the viscosity parameter proposed by \cite{Shakura1973}, $\Omega_{\rm K}$ is the Keplerian angular velocity.

In the present study, the gas is assumed to be composed of hydrogen and helium, whose relative mass abundances are denoted using $X$ and $Y$, respectively. The mean molecular weights of electrons and ions are given by $\mu_{\rm e}=2/(1+X)$) and $\mu_{i}=4/(4X+Y)$, respectively, and then the mean molecular weight of gas reads $\mu=4/(6X+Y+2)$. The electron ($n_{\rm e}$) and ion ($n_{\rm i}$) number densities equal $n_{\rm e,i}=\rho/(\mu_{\rm e,i}m_{\rm p})$, where $m_{\rm p}$ is the proton mass. We employ the ideal gas equation of state, $p=(\gamma-1)e=\frac{\rho k T_{\rm g}}{\mu m_{\rm p}}$, where $T_{\rm g}$ is the gas temperature, $\gamma$ is the adiabatic index, and $k$ is the Boltzmann constant. Here, we set $\gamma=5/3$, $X=0.76$ and $Y=0.24$, and then $\mu\approx0.59$. In our simulations, the abundances of hydrogen and helium is very close to the solar abundances.

For opacities, we account for Thomson scattering and bremsstrahlung. We take the Thomson scattering opacity to be $\kappa_{\rm s}=0.2(1+X)\rho$. The bremsstrahlung Planck-mean opacity \citep{Rybicki1979} reads
\begin{equation}
\kappa_{\rm P}=6.298\times10^{-24}\overline{n}n_{e}\overline{g}R(T_{\rm e})T_{\rm e}^{-\frac{7}{2}}.
\label{kappa}
\end{equation}
Here, we define $\overline{n}$ as $\overline{n} = \sum_{j}(n_{\rm i})_{j}Z_{j}^2 = \rho/m_{\rm p}$, where $Z_{j}$ denotes the charge of the $j$th ion species. Equation \ref{kappa} employs a Gaunt factor of $\overline{g} = 1.2$ and a relativistic correction given by $R(T_{\rm e}) = 1 + 4.4 \times 10^{-10} T_{\rm e}$ \citep{Rybicki1979}. For simplicity, we assume that the electron temperature ($T_{\rm e}$) is equal to the gas temperature ($T_{\rm g}$).

\subsection{Numerical methods and simulation setup} \label{sec:methods}
To numerically solve Equations \ref{cont}--\ref{RadenergyEquation}, we employ an explicit-implicit finite difference scheme, the details of which are provided in the Appendix. All runs are computed in spherical coordinates ($r$, $\theta$, $\phi$), with the origin located at the center of a BH of mass $M_{\rm bh} = 10 M_{\odot}$. The computational domain, discretized into $N_{\rm r} \times N_{\theta}$ grid cells, covers the angular range of $0 \leq \theta \leq \pi/2$ and the radial range of $2 r_{s} \leq r \leq r_{\rm out}$, where $r_{\rm out}$ varies depending on the specific run. According to the mass accretion rate, we determine the value of $r_{\rm out}$ and then apply various grid resolutions to discrete the computational domain. In general, when the mass accretion rate is low, both $r_{\rm out}$ and the number of grid points are correspondingly small. Due to that the computational domain spans 4 to 6 orders of magnitude in radius, we employ a non-uniform grid to adequately resolve both the accretion flows within $100r_{\rm s}$ and the extended, large-scale outflows. In the angular direction, the domain of $0 \leq \theta \leq \pi/6$ is divided into 30 uniformly angular zones, while the domain of $\pi/6 \leq \theta \leq \pi/2$ is divided into 98 non-uniform angular zones, with $\Delta \theta_{i+1}/\Delta \theta_{i}=0.9892$. In the radial direction, the domain is divided into four segments with varying resolutions. The size of the radial zones increases progressively from the inner to the outer radius. (1) 20 radial zones are uniformly distributed within $2r_{\rm s}\le r \le 3r_{\rm s}$; (2) 200 radial zones with $\Delta r_{i+1}/\Delta r_{i}=1.01797191$ are non-uniformly distributed within $3r_{\rm s}\le r \le 100r_{\rm s}$; (3) 80 radial zones with $\Delta r_{i+1}/\Delta r_{i}=1.02275394$ are non-uniformly distributed within $100r_{\rm s}\le r \le 500r_{\rm s}$; (4) In the outermost region where $500 r_{\rm s} < r \leq r_\text{out}$, different grid width ratios are set based on the value of $r_\text{out}$. When $r_\text{out} = 10^4 r_{\rm s}$, we set $\Delta r_{i + 1}/\Delta r_i = 1.02698310$. When $r_\text{out} = 2 \times 10^4r_{\rm s}$, we set $\Delta r_{i + 1}/\Delta r_i = 1.0260674$. When $r_\text{out} = 10^5r_{\rm s}$, we set $\Delta r_{i + 1}/\Delta r_i = 1.02647679$. When $r_\text{out} = 10^6r_{\rm s}$, we set $\Delta r_{i + 1}/\Delta r_i = 1.02628669$. The purpose of this setup is to reduce computational load while enhancing the resolution of accretion flows within $100r_{\rm s}$, and simultaneously maintaining adequate resolution for outflows propagating to larger scales.

\begin{table}
    \begin{center}
    \caption{The basic parameters of simulation setup}
    \begin{tabular}{ccc}
    \hline\noalign{\smallskip} \hline\noalign{\smallskip}
    Parameters & Value & Definition\\
    \hline\noalign{\smallskip}
    $M_{\rm bh}$ & $10M_{\odot}$      & Mass of black hole   \\
    $r_{\rm s}$  & $2GM_{\rm bh}/c^2$ & Schwarzschild radius \\
    $\gamma$     & 5/3                & Adiabatic index      \\
    $X$          & 0.76               & Hydrogen abundance   \\
    $Y$          & 0.24               & Helium abundance     \\
    $\alpha$     & 0.1                & $\alpha$-viscous parameter \\
    \hline\noalign{\smallskip}
    \end{tabular}
    \end{center}
\end{table}

\begin{table*}
    \begin{center}
    \caption{Summary of simulations}\label{sum}
    \begin{tabular}{ccccccccccc}
    \hline\noalign{\smallskip} \hline\noalign{\smallskip}
    Run & $\dot{M}_{\rm inj}$ & $r_{\rm out}$ & $N_{\rm r}\times N_{\theta}$ & t & $\dot{M}_{\rm bh}$ & $\dot{M}_{\rm out}$ & $L_{\rm rad}$ & $\eta_{\rm rad}$ & $L_{\rm kin}$ & $\eta_{\rm kin}$\\
        & ($\dot{M}_{\rm Edd}$) & ($r_{\rm s}$) & & ($GM_{\rm BH}/c^3$) & ($\dot{M}_{\rm Edd}$) & ($\dot{M}_{\rm Edd}$) & ($L_{\rm Edd}$) & & ($L_{\rm Edd}$) &\\
    \hline\noalign{\smallskip}

    R1 & $10^2$ & $10^4$ & $420\times128$ & $1.0\times10^5$ & $4.2\times10^1$ & 5.9 & 4.5 & $1.1\times10^{-2}$ & 1.8 & $4.5\times10^{-3}$\\
    R2 & $5\times10^2$ & $2\times10^4$ & $450\times128$ & $5.3\times10^6$ & $1.4\times10^2$ & $2.3\times10^2$ & 5.6 & $4.0\times10^{-3}$ & 2.7 & $1.9\times10^{-3}$\\
    R3 & $10^3$ & $10^5$ & $510\times128$ & $5.3\times10^6$ & $2.6\times10^2$ & $6.4\times10^2$ & 5.7 & $2.2\times10^{-3}$ & 4.6 & $1.7\times10^{-3}$\\
    R4 & $10^4$ & $10^5$ & $510\times128$ & $8.6\times10^6$ & $2.1\times10^3$ & $7.7\times10^3$ & 11.3 & $5.4\times10^{-4}$ & 65.8 & $3.1\times10^{-3}$\\
    R5 & $10^5$ & $10^6$ & $600\times128$ & $9.6\times10^6$ & $2.1\times10^4$ & $7.6\times10^4$ & 60.4 & $2.9\times10^{-4}$ & 772.6 & $3.6\times10^{-3}$\\

    \hline\noalign{\smallskip}

    \end{tabular}
    \end{center}
    \begin{list}{}{}
    \item\scriptsize{\textit{Notes} Column 1 lists the name of each simulation run. Column 2 presents the mass injection rate ($\dot{M}_{\rm inj}$), expressed in units of the Eddington accretion rate ($\dot{M}_{\rm Edd} \equiv 10 L_{\rm Edd}/c^2$). Column 3 specifies the location of the outer boundary of the computational domain in the radial ($r$) direction. Column 4 indicates the total number of grid cells used in the simulation. Column 5 provides the evolution time for each run. Columns 6 and 7 provide the mass accretion rate onto the BH ($\dot{M}_{\rm bh}$) and the mass outflow rate at $10^4\,r_{\rm s}$, in units of the Eddington accretion rate ($\dot{M}_{\rm Edd}$). Column 8 shows the radiative luminosity ($L_{\rm rad}$, see Equation \ref{lum_rad} for its definition) at the outer boundary, given in units of $L_{\rm Edd}$. Column 9 gives the radiative efficiency, defined as $\eta_{\rm rad} \equiv L_{\rm rad} / (\dot{M}_{\rm bh}c^2)$. Column 10 presents the kinetic luminosity ($L_{\rm kin}$; see Equation \ref{lum_kin} for its definition), measured in units of $L_{\rm Edd}$ at a radius that varies depending on the simulation run. For runs R1--R4, this radius corresponds to the outer boundary of the computational domain, whereas for run R5, where not all gas reaches the outer boundary, the radius is set to $10^{5}\,r_{\rm s}$. Finally, Column 11 lists the efficiency of kinetic energy release, defined as $\eta_{\rm kin} \equiv L_{\rm kin}/(\dot{M}_{\rm bh}c^2)$.}
    \end{list}
\end{table*}

\begin{figure}
\includegraphics[width=0.48\textwidth]{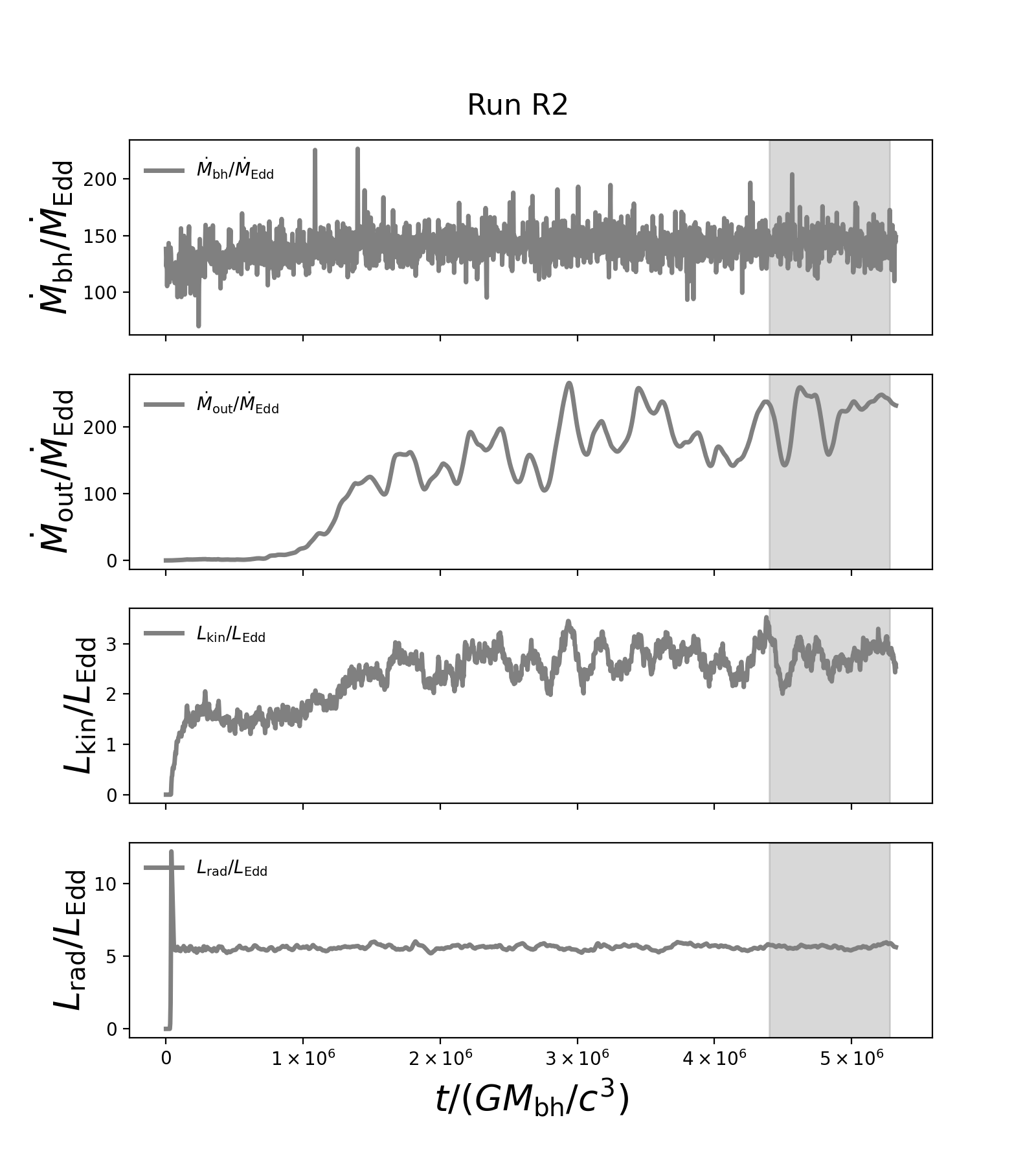}
\includegraphics[width=0.45\textwidth]{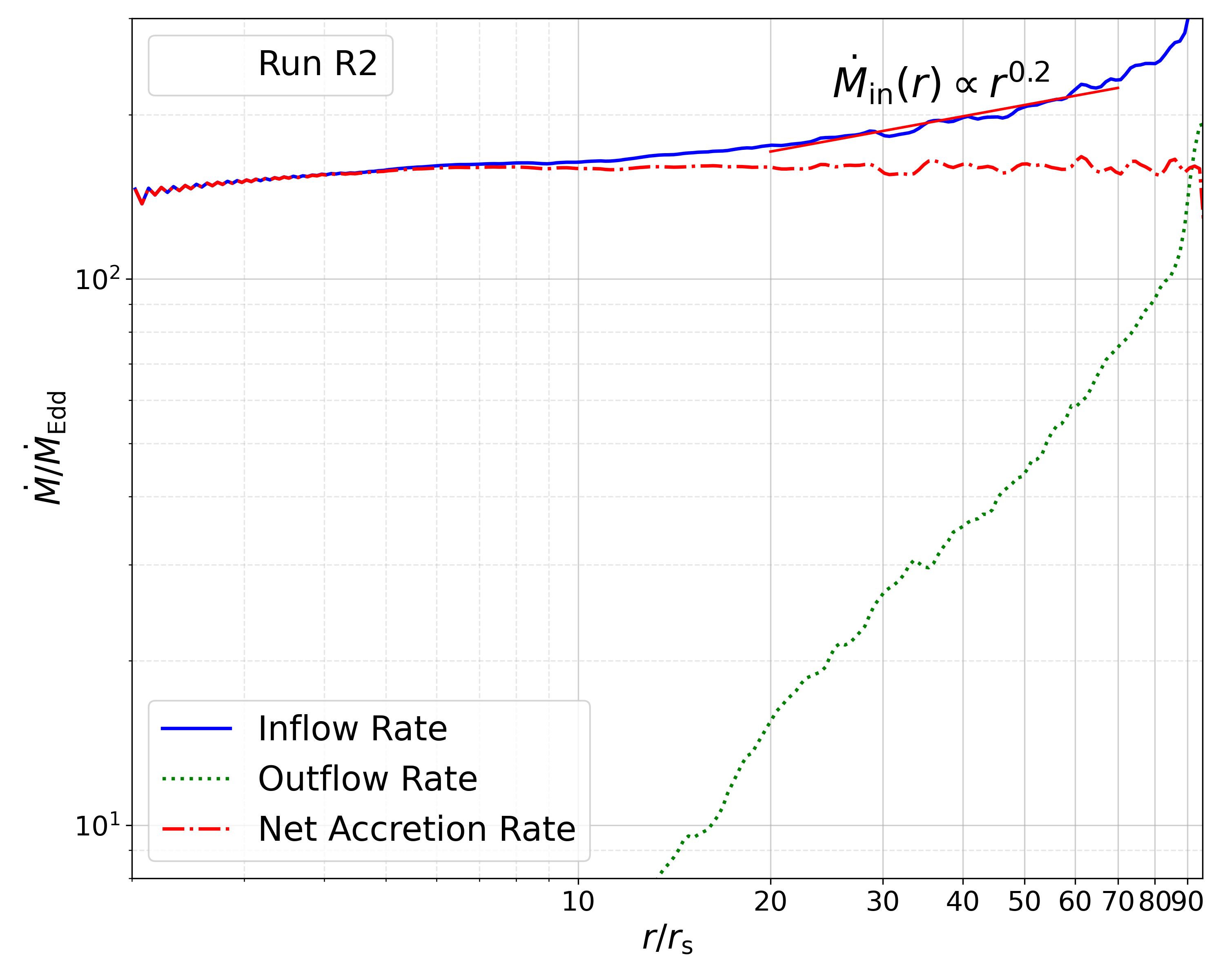}
\ \centering \caption{Temporal evolution of key physical quantities and radial profiles of the time-averaged mass flow rates for run R2. Upper panel: time evolution of the BH mass accretion rate, mass outflow rate at the outer boundary, kinetic luminosity, and radiation luminosity. Lower panel: radial profiles of the time-averaged mass inflow (solid), outflow (dotted), and net accretion (dash-dotted) rates.}
\label{fig0_Mdot_R2}
\end{figure}

\begin{figure}
\includegraphics[width=0.48\textwidth]{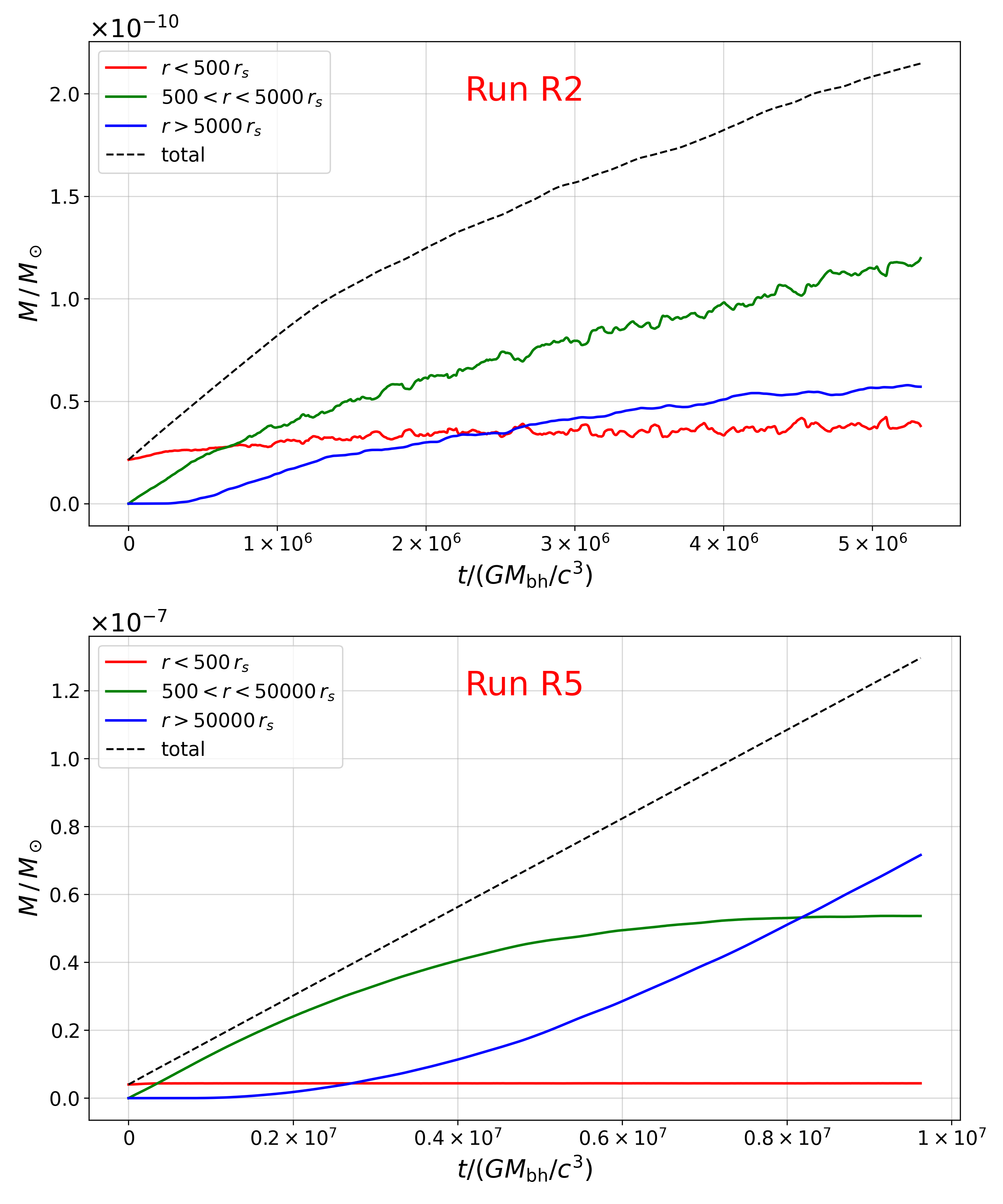}
\ \centering \caption{Temporal evolution of gas mass in the computational domain for run R2 (upper panel) and R5 (lower panel). Curves of different colors denote the mass contained within each region. The dashed black line denotes the total mass in the computational domain. }
\label{fig0_M}
\end{figure}

At the boundaries in the $r$-direction, we apply an absorbing inner boundary condition and an outflow outer boundary condition. For hydrodynamic variables, all quantities in the ghost zones, except for the radial velocity ($u_{\rm r}$), are assigned the corresponding boundary values. The radial velocity is set to $u_{\rm r} = \min(0, u_{\rm r})$ at the inner boundary and $u_{\rm r} = \max(0, u_{\rm r})$ at the outer boundary to prevent material from flowing into the computational domain. For the radiation flux at the outer boundary, we impose $F_{\rm r} = cE$, corresponding to the optically thin limit. In the $\theta$-direction, we impose axisymmetric boundary conditions at $\theta = 0$ and reflective symmetry at $\theta = \pi/2$.

In accretion disk simulations, a standard approach involves initializing a gas reservoir, such as a torus, within the computational domain. However, because our simulations span multiple orders of magnitude in temporal scales, this initial gas supply is eventually depleted by accretion. To maintain steady-state accretion over such extended periods, continuous mass injection is employed as an alternative method. Continuous matter injection from the outer boundary introduces two distinct artifacts: (1) the injected material gains kinetic energy from gravitational work before reaching the circularization radius, causing a larger fraction to be centrifugally driven into outflows that do not originate from the accretion flow and thus misrepresent its intrinsic properties; and (2) the incoming stream collides with outgoing outflows. To eliminate both issues while maintaining steady accretion, we instead inject material directly at the circularization radius within the computational domain, which is initially filled with a hot and rarefied gas. Subsequently, gases are injected into the region defined by $95r_{\rm s} \leq r \leq 105r_{\rm s}$ and $\frac{20}{9}\pi \leq \theta \leq \frac{1}{2}\pi$, with a mass injection rate of $M_{\rm inj}$. The parameter $\dot{M}_{\rm inj}$ is taken as a model parameter to adjust the mass accretion rate of accretion flow. 

Within the injection region, the gas density is determined by $M_{\rm inj}$. Specifically, the gas density at time $t + dt$ is updated according to $ \rho(t + dt) = \rho(t) + \dot{\rho} dt$, where $\dot{\rho} \equiv {\dot{M}_\text{inj}}/{\Delta V_\text{inj}}$, $dt$ is the time step, $\Delta V_{\rm inj}$ is the volume of the injection region, $\rho(t)$ is the density at time $t$, and $\rho(t+dt)$ is the density at time $t+dt$, respectively. The gas velocity is updated in accordance with the momentum conservation: $ \mathbf{u}(t + dt) = {(\rho(t) \mathbf{u}(t) + \mathbf{u}_\text{inj} \dot{\rho}_\text{inj} dt)}/{\rho(t+dt)}$, where $\mathbf{u}_\text{inj}$ is the velocity of the injected gases, and $\mathbf{u}(t)$ and $\mathbf{u}(t+dt)$ are the velocities within the injection region at times $t$ and $t+dt$, respectively. We assume that the injected gas possesses only rotational velocity, with zero velocity components in other directions, i.e., $u_{r,\text{inj}} = u_{\theta,\text{inj}} = 0$. The rotational velocity of the injected gases is set equal to the local Keplerian velocity, such that the azimuthal component is given by $u_{\phi,\text{inj}} = {\sqrt{GM_\text{BH} r}}/{(r - r_\text{s})}$. To update the pressure, we assume that the injected gases have the same temperature as the pre-existing gases in the injection region at time $t$, denoted as $T_\text{g}(t)$. The pressure at time $t+dt$ is updated as follows: $ p(t + dt) = {\rho(t + dt) k T_g(t)}/{\mu m_\text{p}}$.

\section{Results} \label{sec:results}

The model setup parameters are summarized in Table 1. We first perform numerical simulations within a region of $r \leq 500\,r_{\rm s}$. Once the accretion flow within this region has reached a quasi-steady state, we expand the computational domain to $2r_{\rm s} \leq r \leq r_{\rm out}$, setting this expansion time as $t = 0$. Consequently, outflows originating from $r \leq 500\,r_{\rm s}$ can propagate to larger radii. This setup purposefully excludes transient outflows produced during the initial injection phase, which do not reflect the true properties of outflows in quasi-steady accretion state. After a quasi-steady state is established in the accretion flow, the outflows originating from $r \leq 500\,r_{\rm s}$ genuinely represent the system's steady-state outflow properties.

To demonstrate that the accretion flow in the simulations has reached a steady state, Figure~\ref{fig0_Mdot_R2} presents the temporal evolution of key physical quantities along with the radial profiles of the time-averaged mass flow rates for run R2. The upper panel illustrates the time evolution of the BH mass accretion rate, mass outflow rate, kinetic luminosity, and radiation luminosity. Here, the BH mass accretion rate is defined as the net mass accretion rate measured at the inner boundary, whereas the mass outflow rate is measured at the outer boundary. The kinetic and radiation luminosities are defined according to Equations~\eqref{lum_kin} and \eqref{lum_rad}, respectively, and are also evaluated at the outer boundary. The shaded area in the figure denotes the time interval utilized for data analysis. The values presented in Table 2 represent the data averaged over this designated time interval. According to upper panel, it can be observed that these quantities exhibit slight oscillations around a constant value following $t=2\times10^6 GM_{\rm bh}/c^3$. The radiative luminosity displays minor fluctuations across all evaluated physical parameters. Notably, it remains insensitive to fluctuations in the accretion rate, which further indicates that the radiation field responds insensitively to the dynamics of the accretion flow.

Lower panel shows the radial profiles of the time-averaged mass inflow rates, outflow rates and net accretion rates for Run R2. The mass inflow rate ($\dot{M}_{\rm in}$) and outflow rate ($\dot{M}_{\rm out}$) are defined as:
\begin{equation}
	\dot{M}_{\rm in}(r) = -2\pi r^2 \int_{0}^{\pi}\rho \ \text{min}(v_r,0)\sin{\theta}\ d\theta,
\end{equation}
\begin{equation}
	\dot{M}_{\rm out}(r) = 2\pi r^2 \int_{0}^{\pi}\rho \ \text{max}(v_r,0)\sin{\theta}\ d\theta.
\end{equation}
The net accretion rate ($\dot{M}_{\rm net}$) is given by $\dot{M}_{\rm net}(r) = \dot{M}_{\rm in}(r) - \dot{M}_{\rm out}(r)$. These rates are first computed for each individual snapshot and subsequently time-averaged over 500 data files recorded at equal time intervals. As shown in Figure~\ref{fig0_Mdot_R2}, the net accretion rate is nearly constant with radius within $90\, r_{\rm s}$, confirming that the accretion flow in Run R2 has achieved a quasi-steady state. Similar behavior is observed across the other runs. The net accretion rate curve is relatively smooth with fewer oscillations, indicating that the fluctuations in various physical quantities are effectively canceled out through time averaging over the 500 data files.

\begin{figure*}
\includegraphics[width=0.49\textwidth]{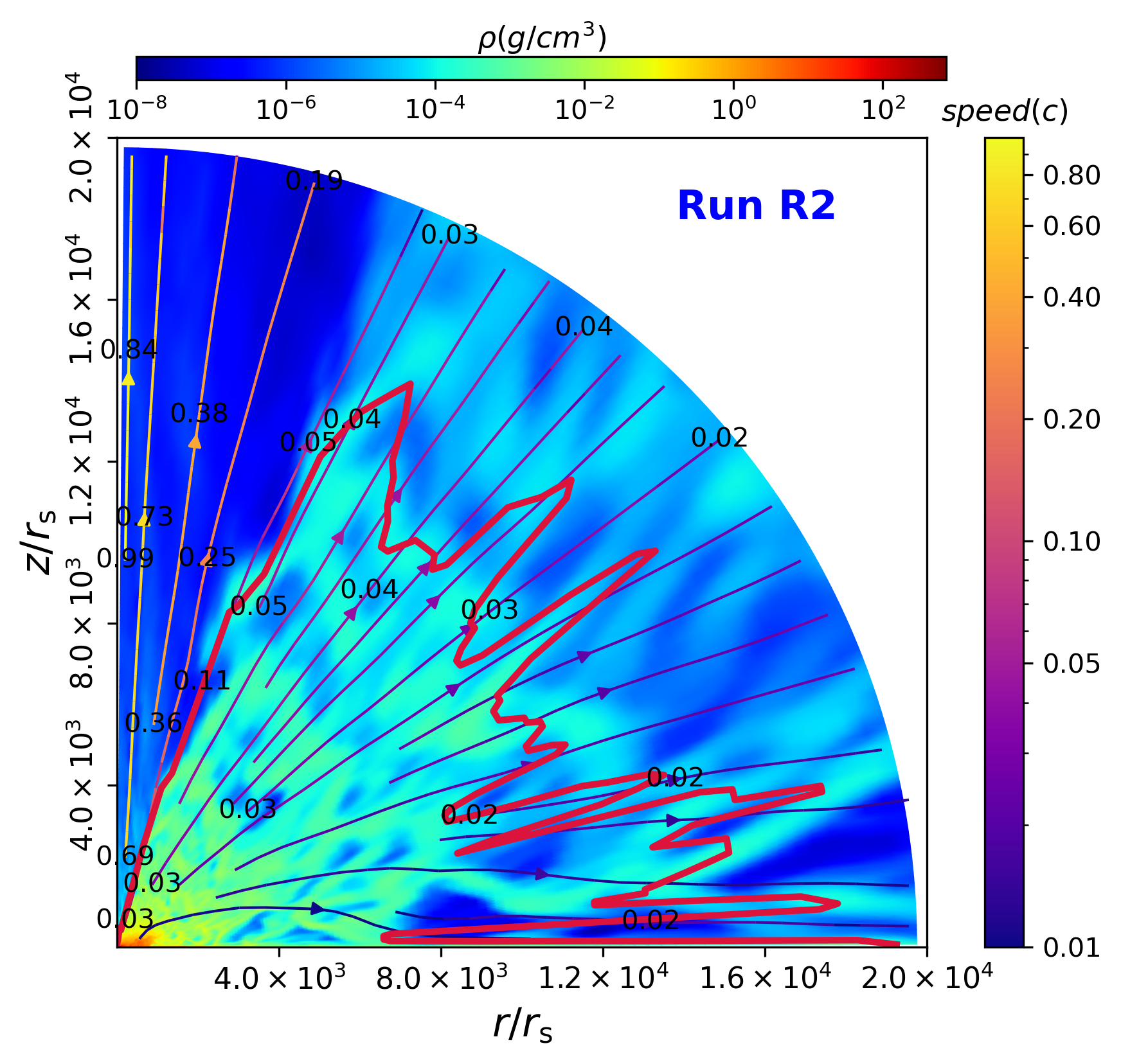}
\includegraphics[width=0.49\textwidth]{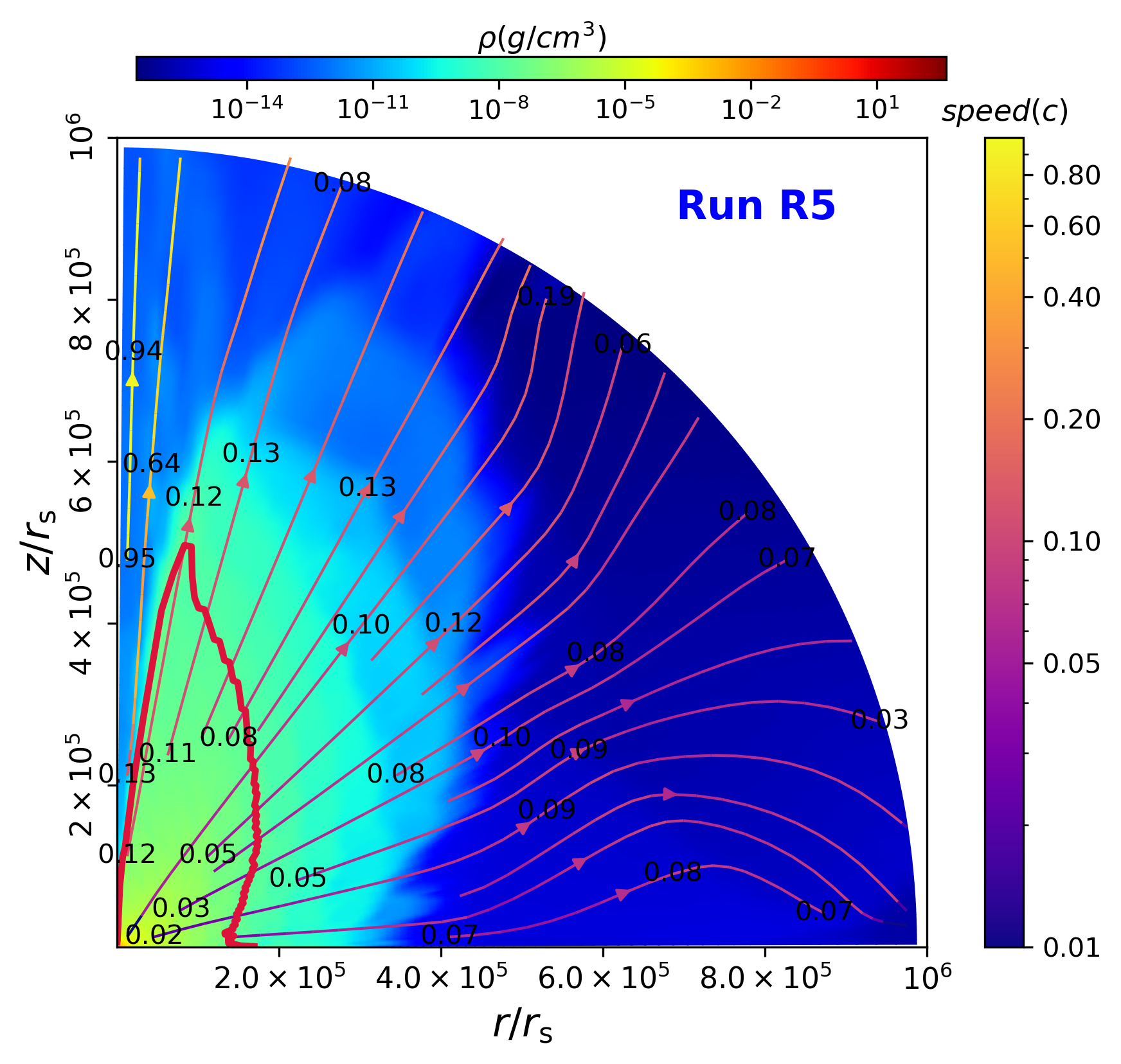}
\ \centering \caption{Snapshot of the density and velocity distribution for runs R2 (left panel) and R5 (right panel). Color represents density, while streamlines indicate the poloidal velocity field; the color of the streamlines corresponds to the magnitude of the poloidal velocity. The numerical values shown in this figure denote the magnitude of the poloidal velocity, expressed in units of the speed of light, at the corresponding locations.}
\label{fig1_R2andR5}
\end{figure*}

The basic properties of the five simulation runs are summarized in Table 2, where the radiative and kinetic luminosities (defined in Equations \ref{lum_rad} and \ref{lum_kin}, respectively) are evaluated within the quasi-steady outflow region. For all runs, the radiation luminosity is measured at the outer boundary. As shown in Figure \ref{fig3_lum}, it remains nearly constant near the outer boundary, indicating that the choice of measurement radius does not significantly affect the result. Similarly, the kinetic luminosities for Runs R1–R4 are measured at the outer boundary, exhibiting a comparable spatial invariance. In Run R5, however, not all the gas reaches the outer boundary. Instead, its kinetic luminosity remains nearly constant over the radial range of $2\times10^4\text{--}3\times10^5\,r_{\rm s}$, which corresponds to its quasi-steady outflow region. Consequently, the kinetic luminosity for Run R5 is measured at $10^5\,r_{\rm s}$. However, the radiative luminosity is still measured at the outer boundary, since it is only within the range $3\times10^5$--$10^6\,r_{\rm s}$ that it becomes nearly independent of radius. If the radiative luminosity is instead measured at $10^5\,r_{\rm s}$, it increases by about 166\% and reaches about 160$L_{\rm Edd}$. The choice of measurement radius therefore introduces a uncertainty in the radiative luminosity and, correspondingly, in the radiative efficiency. Nevertheless, this still represents only a minor fraction of the total luminosity. Overall, the total luminosity are insensitive to the choice of measurement radius within the radial range over which the total luminosity remains nearly constant.

The mass outflow rate listed in Table 2 is evaluated at $10^4\,r_{\rm s}$. From there to the outer boundary it falls by 10\%, 55\%, and 49\% in runs R2, R3, and R4, respectively. The larger decline in runs R3 and R4 likely reflects their more extended computational domain, whose outer boundary lies at a substantially greater radius than in run R2. In run R5, the outer boundary is placed at a still larger radius than in runs R3 and R4, and most of the outflowing material has not reached it by the end of the simulation. The decline of outflow rate in runs R3 and R4 has only a limited effect on the kinetic power of outflows (refer to Figure \ref{fig3_lum}). With $\dot{M}_{\rm out}$ evaluated at $10^4\,r_{\rm s}$, the fraction of the injected mass that is either accreted by the BH or carried away in the outflow increases from 48\% in run R1 to 97--98\% in runs R4 and R5. To understand why this fraction is relatively low in runs R1 and R2, we evaluate the temporal evolution of the gas mass in the computational domain for two representative runs, R2 and R5, and show it in Figure \ref{fig0_M}. In both runs, the gas mass within the region of $r<5\times10^2\,r_{\rm s}$ remains nearly constant with time. In run R2, the mass within the region of $r>5\times10^3\,r_{\rm s}$ increases slowly after $t=4\times10^6\,GM_{\rm bh}/c^3$, while the gas within the region of $5\times10^2\,r_{\rm s}<r<5\times10^3\,r_{\rm s}$ accumulates continuously; the increase in total mass reflects accumulation in this intermediate region. Run R1 behaves similarly, with the mass within the region of $r<1\times10^2\,r_{\rm s}$ remaining nearly constant. For run R5, the mass within the region of $5\times10^2\,r_{\rm s}<r<5\times10^4\,r_{\rm s}$ is nearly constant after $t=8\times10^6\,GM_{\rm bh}/c^3$, and the continued increase in total mass can be understood as outflowing material that has not yet crossed the outer boundary. Across all runs, the accretion-dominated region shows no appreciable gas accumulation; in runs R1 and R2, accumulation is confined to the outflow-dominated region. In runs R1 and R2, a fraction of the gas does not attain the local escape velocity and instead falls back as an inflow in the region of $10^2\,r_{\rm s}<r<10^3\,r_{\rm s}$. Meanwhile, as shown in Figure \ref{fig0_Mdot_R2}, the mass outflow rate at the outer boundary remains nearly constant on average after $t=2\times10^6\,GM_{\rm bh}/c^3$, despite substantial fluctuations. This suggests that the outflows in runs R1 and R2 reach a quasi-steady state over the simulated interval. On the other hand, their kinetic power is not a dominant component of the energy output in the outflow-dominated region (see Figure~\ref{fig3_lum}). In runs R4 and R5, the inflow is negligible for $r>200\,r_{\rm s}$.

\subsection{An overview of outflows}

In runs R1--R4, the outflows have already reached the designated outer boundary. In contrast, in run R5, where the outer boundary is set at a greater distance from the BH, not all outflows propagate to this boundary. Figure \ref{fig1_R2andR5} presents a snapshot of the density and velocity distribution for two fiducial runs (runs R2 and R5). As shown in Figure \ref{fig1_R2andR5}, there are significant differences in the outflow structures between runs R2 and R5. Specifically, (1) in run R2, the density distribution exhibits a certain degree of clumpiness, whereas run R5 shows a smooth density distribution without any clumpy features. We can also observe clumpiness in runs R1, R3 and R4. As the grid resolution beyond $r=500\,r_{\rm s}$ decreases from run R1 to run R5, it becomes difficult to resolve small-scale structures in runs with higher accretion rates. Comparing runs R3 and R4, which employ the same grid resolution, we observe that the density distribution in R4 is noticeably smoother. This suggests that the progressive smoothing of density distributions from run R1 to run R5 is attributable to intrinsic physical factors rather than differences in grid resolution. (2) Runs R2 and R5 display a funnel-shaped structure near the axis, where high-velocity, low-density outflows are present, as well as low-velocity, wide-angle wind regions. Similar features are observed in other runs. The opening angle of the funnel is large in runs R2 and R3, whereas it is small in runs R4 and R5. (3) As the mass outflow rate increases, the scattering photosphere extends outward. The scattering photosphere is defined as the location where the electron scattering optical depth ($\tau_{\rm es}$), measured inward from the outer boundary along the radial direction, equals unity.

\begin{figure*}
\includegraphics[width=0.45\textwidth]{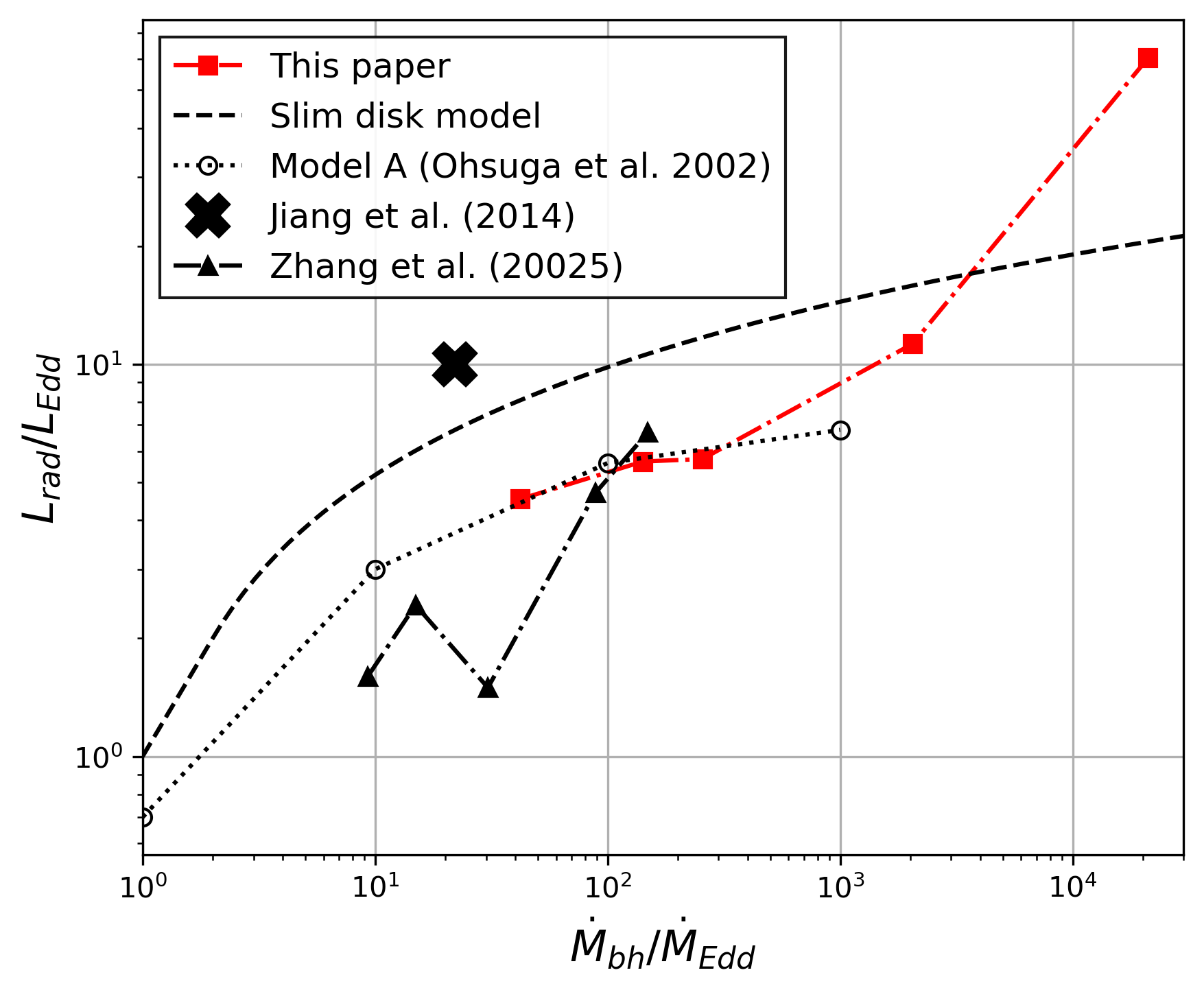}
\includegraphics[width=0.45\textwidth]{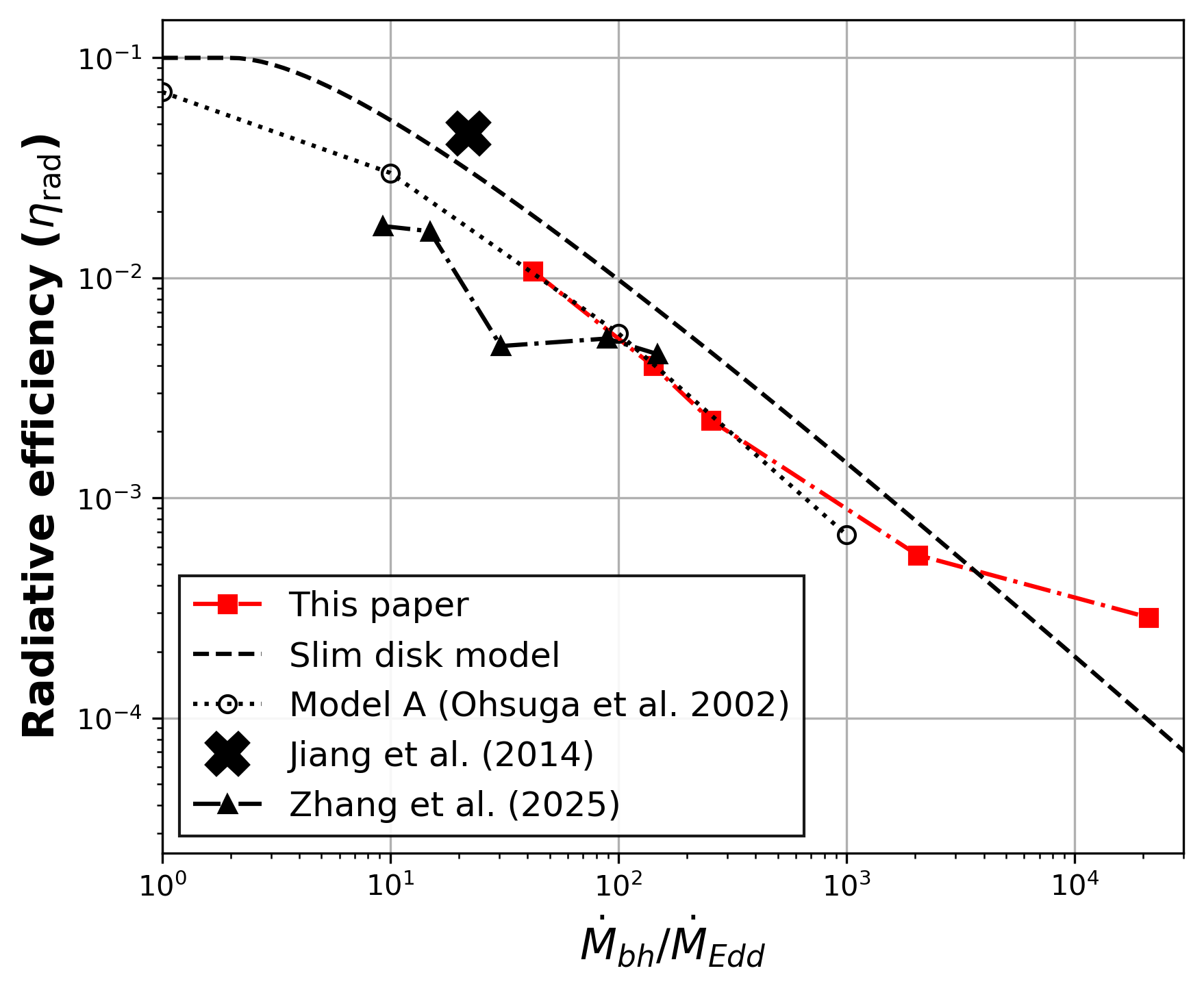}
\ \centering \caption{Dependence of radiative luminosity (left panel) and radiative efficiency (right panel) on the BH accretion rate. A dashed line indicates the predictions of the slim disk model. Hollow symbols correspond to the analytical results from Model A developed by \cite{Ohsuga2002}. The 'X' symbols represent the data reported by \cite{Jiang2014}, while upward-pointing triangles indicate the data from \cite{Zhang2025}. Square symbols denote our results. }
\label{fig2_eta}
\end{figure*}

\subsection{Radiative efficiency}

Figure \ref{fig2_eta} presents the dependence of radiative luminosity (left panel) and radiative efficiency (right panel) on the BH accretion rate. A dashed line in the figure represents the relationships predicted by the slim disk model. The slim disk model describes geometrically thick, super-Eddington accretion flows in which energy transport is primarily governed by radial advection. The luminosity of slim disk or super-Eddington accretion flows is insensitive to the BH accretion rate. According to slim disk theory, the observed luminosity of BH accretion flows is reduced by the photon-trapping effect, resulting in a luminosity that is proportional to the logarithm of the accretion rate \citep{Watarai2001}, as denoted by the dashed line. Hollow symbols in Figure \ref{fig2_eta} correspond to the analytical results from Model A developed by \cite{Ohsuga2002}. Ohsuga et al.'s model indicates that the slim disk model overestimates the luminosity of super-Eddington accretion flows. This overestimation arises because the slim disk model neglects the time delay between the generation of radiative energy within the disk and its subsequent emission at the surface. Furthermore, \cite{Ohsuga2005} corroborated this result using RHD simulations. \cite{Jiang2014} found that vertical advection of radiation, driven by magnetic buoyancy, increases both luminosity and radiative efficiency, as indicated by the `X' symbol in Figure \ref{fig2_eta}. \cite{Zhang2025} implemented GRRMHD simulations and found that both the radiative luminosity and radiative efficiency remain lower than those predicted by slim disk theory, as indicated by the upward-pointing triangles in Figure \ref{fig2_eta}.

Square symbols in Figure \ref{fig2_eta} represent the simulation results obtained in the present study. In previous simulations, the BH accretion rate is lower than $2\times10^2 \dot{M}_{\text{Edd}} $. In the present study, we investigate super-Eddington accretion flows with $\dot{M}_{\text{BH}} > 40 \dot{M}_{\text{Edd}}$. From Figure \ref{fig2_eta}, we can see that runs R1, R2, and R3 are close to the predictions of \cite{Ohsuga2002}'s model. The luminosity and radiative efficiency observed in run R4 are slightly higher than those predicted by the model of \cite{Ohsuga2002}, yet remain below the values anticipated by the slim disk theory. At higher accretion rates, as exemplified by run R5, both the luminosity and radiative efficiency surpass the predictions of the slim disk theory.

\begin{figure*}
\includegraphics[width=0.46\textwidth]{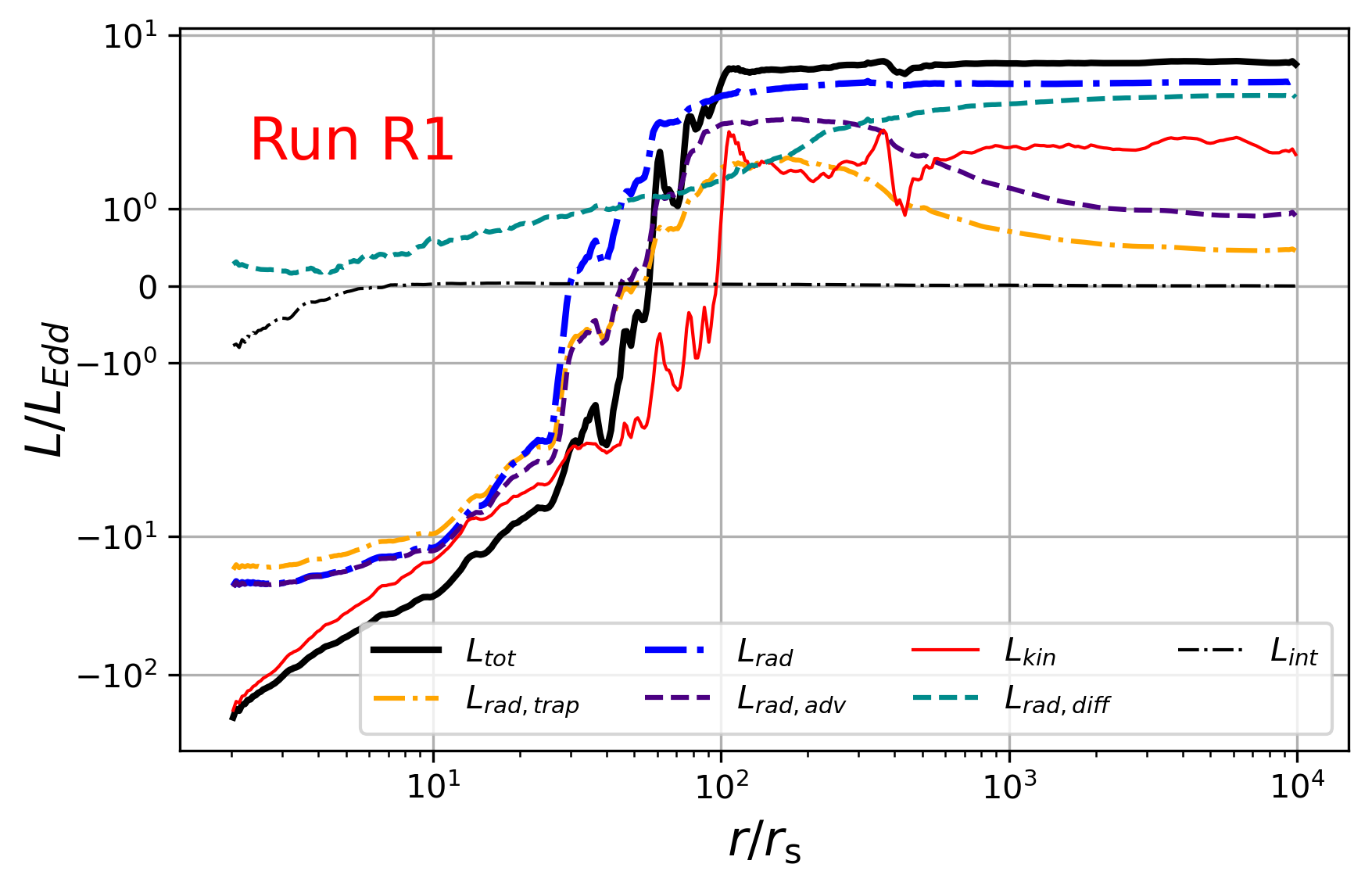}
\includegraphics[width=0.46\textwidth]{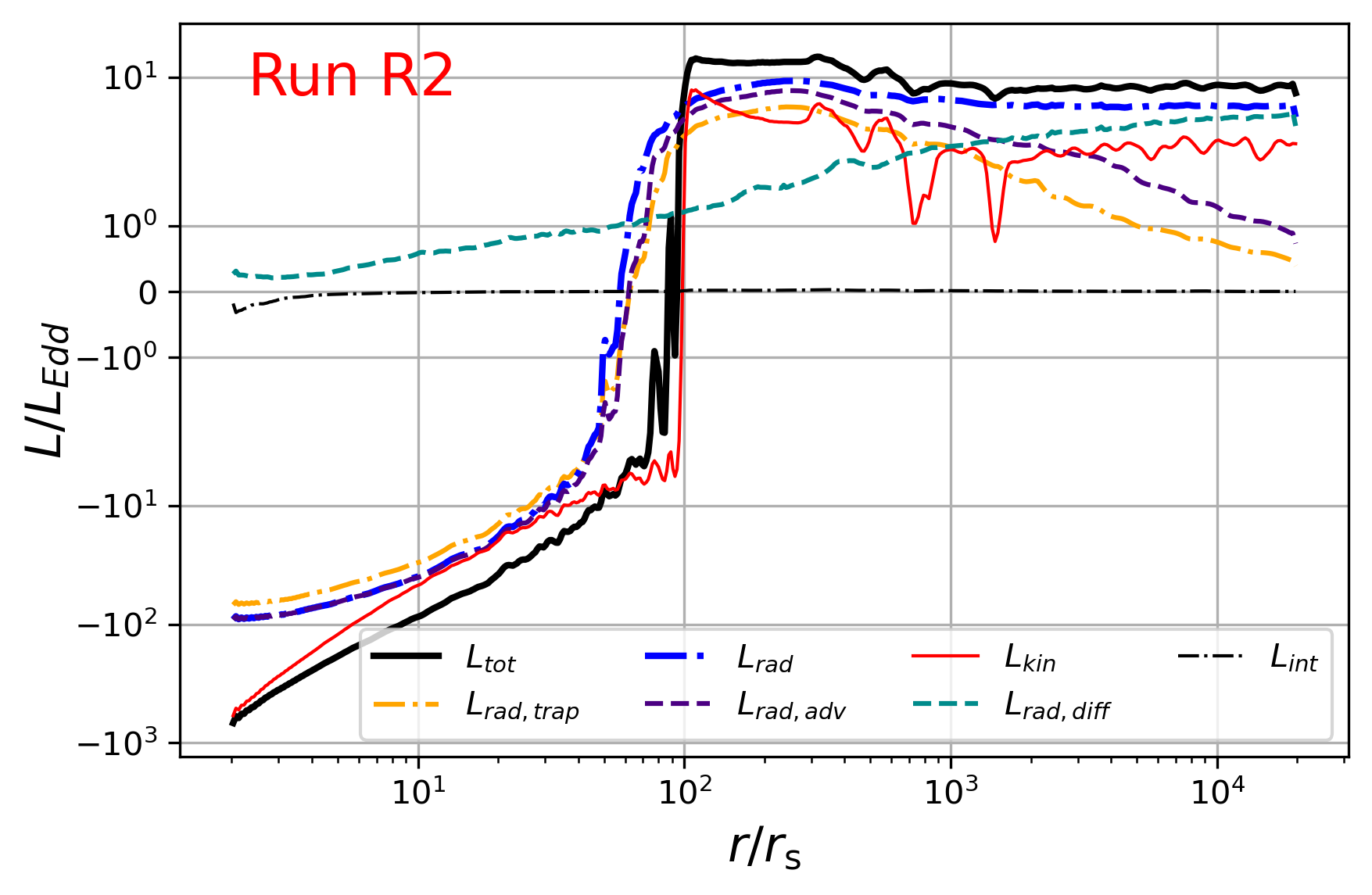}
\includegraphics[width=0.46\textwidth]{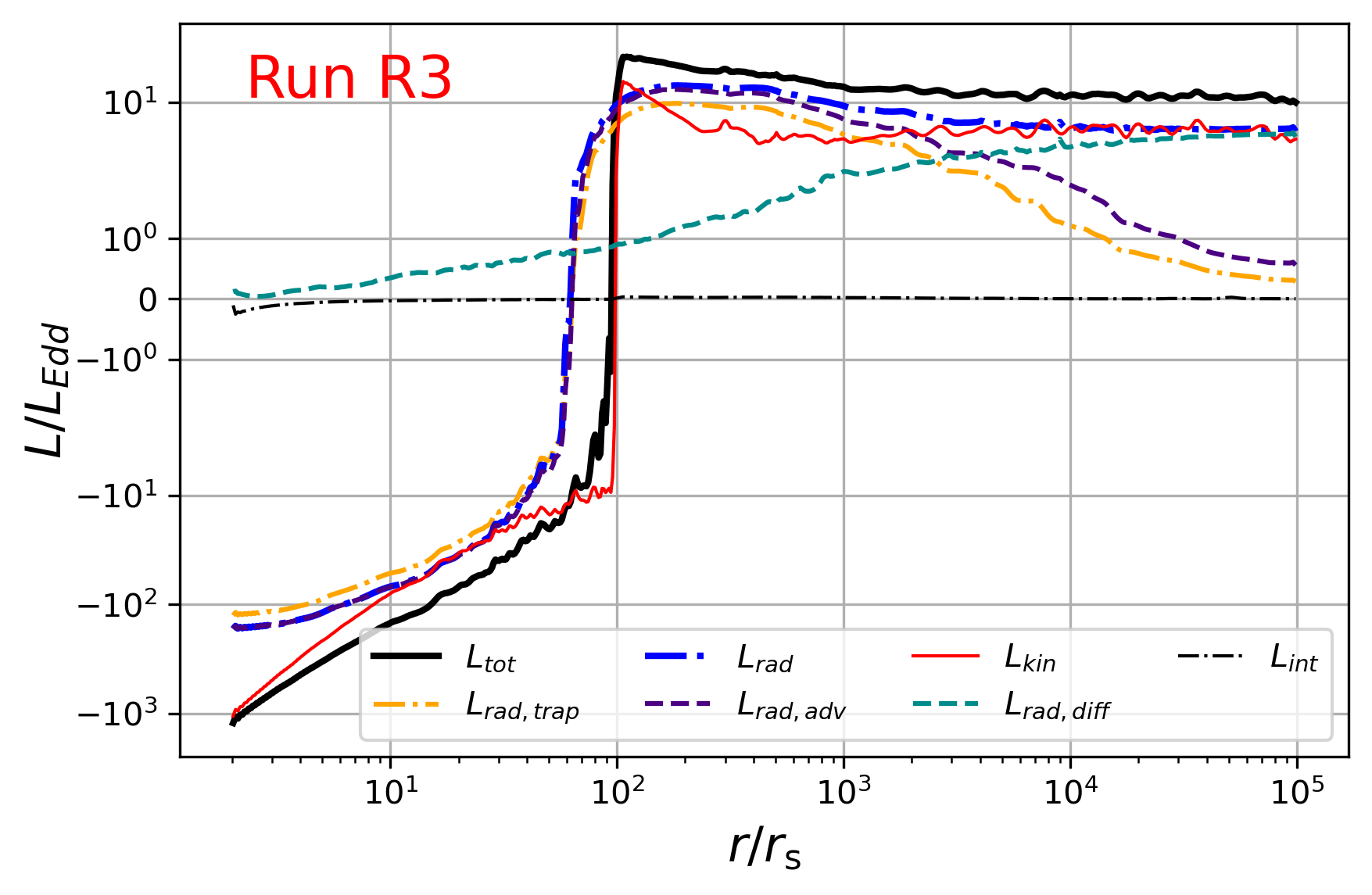}
\includegraphics[width=0.46\textwidth]{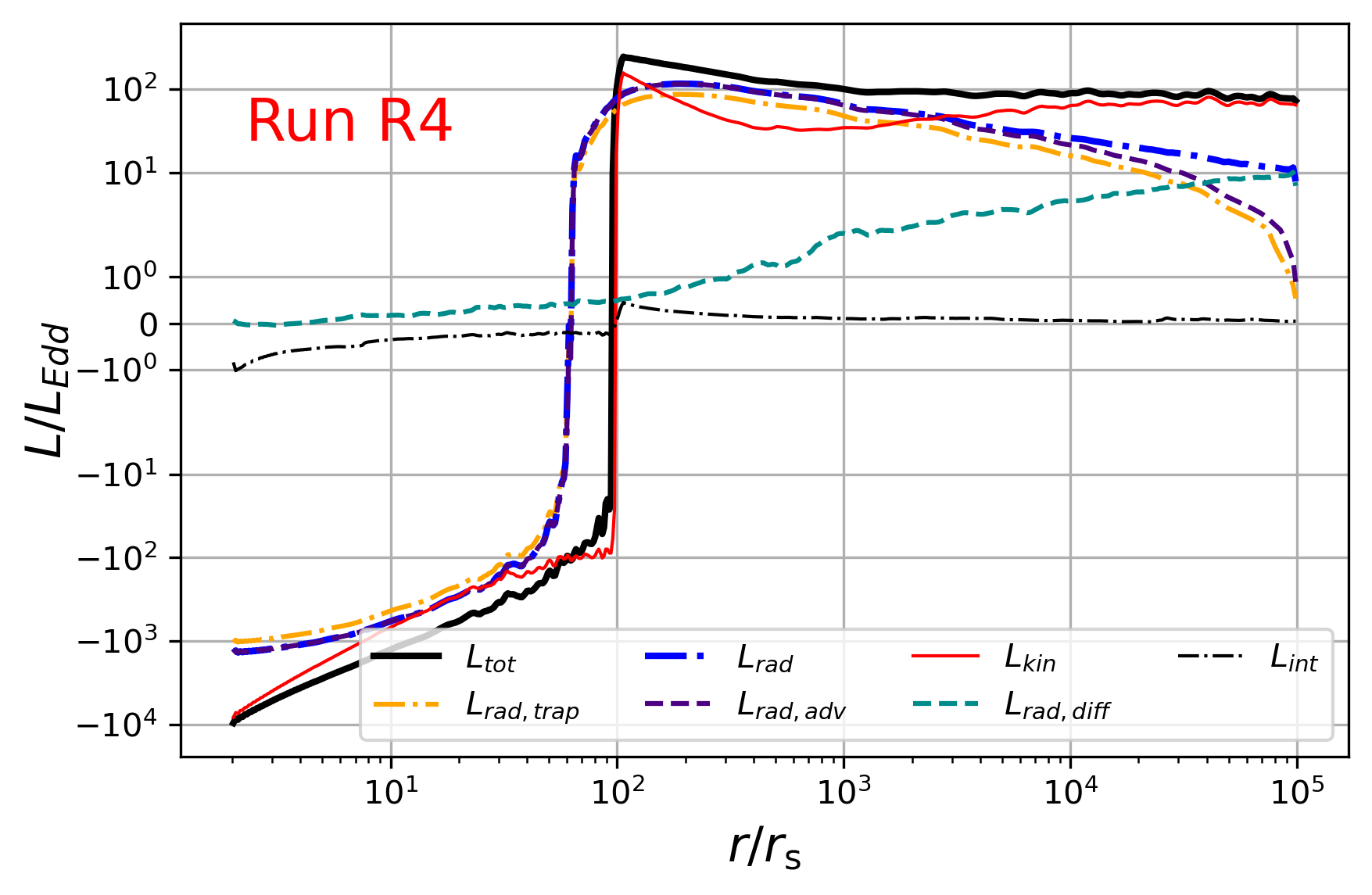}
\includegraphics[width=0.46\textwidth]{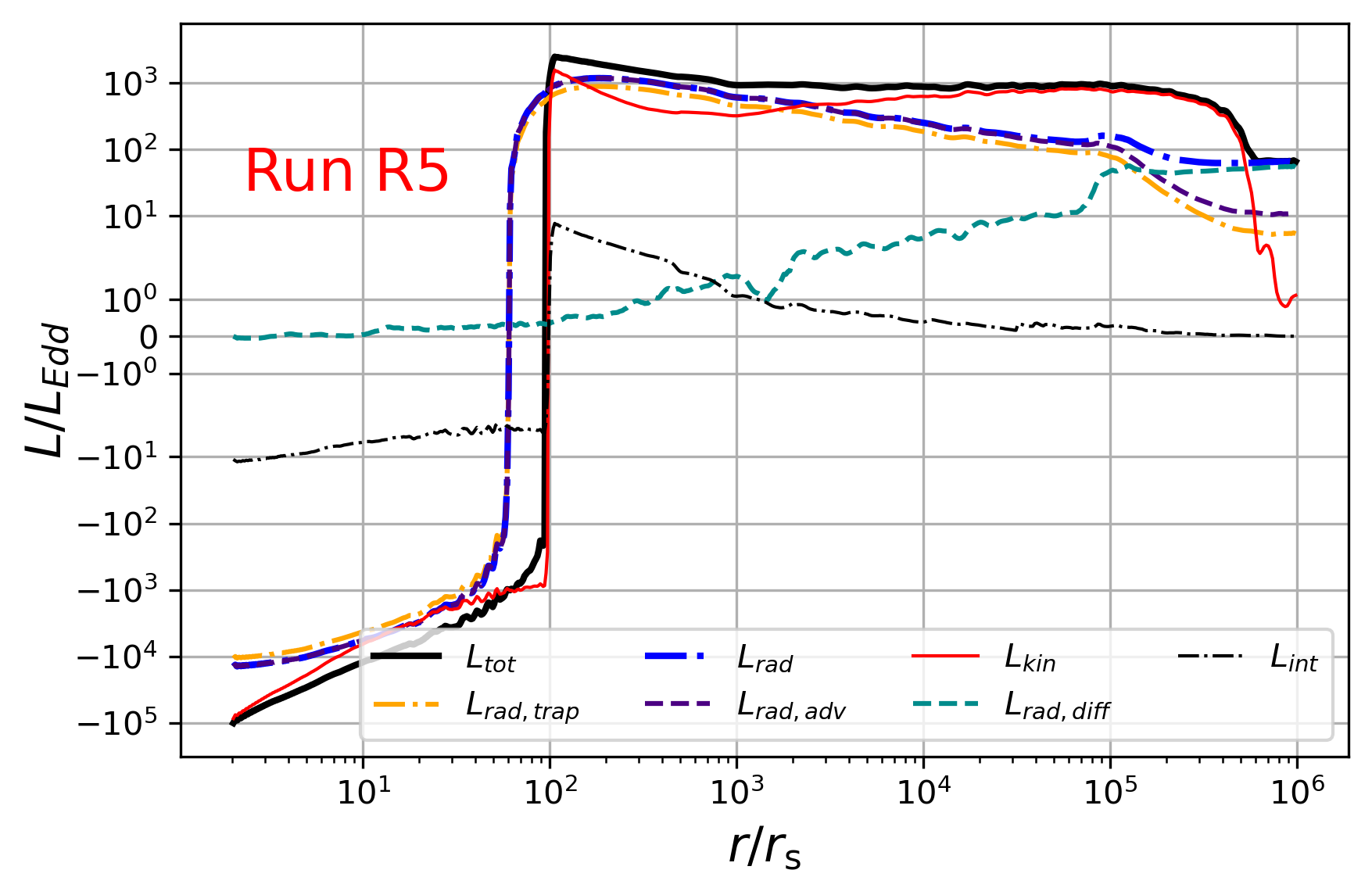}
\ \centering \caption{Radial profiles of various luminosities for runs R1--R5.}
\label{fig3_lum}
\end{figure*}

\subsection{The luminosity of various energy components}

To understand our results, we now analyze the radial distribution of the luminosity of various energy components. Since Equations \ref{cont}--\ref{energyEquation} describe  in the comoving frame associated with the moving gas, the radiation flux ($\bm{F}$) must be transformed from the comoving frame to the rest frame, i.e., as observed by an observer at infinity. The relationship between the $i$-th component of $\bm{F}$ and its corresponding component ($F_{0,i}$) in the rest frame, to first-order accuracy in $u/c$, can be expressed as follows:
\begin{equation}
  {F}_{0,i}={F}_{\rm i}+u_{i}E+\sum_{j} u_{j}P_{ij},
  \label{flux}
\end{equation}
where $P_{ij}$ is the $i$, $j$ component of the radiation stress tensor ($\bm{P}$). In the optically thick diffusion limit, the last term in Equation \ref{flux} equals $u_iE/3$. In Equation \ref{flux}, the first term on the right-hand side corresponds to the radiation diffusion component, while the combined second and third terms represent the radiation advection component. In a comoving frame, a positive radiative flux ($F_{\rm r} > 0$), indicating outward energy transport, may appear as a negative flux ($F_{0,r} < 0$), i.e. inward energy transport in the rest frame. This reversal may occur when the velocity ($u_{\rm r} < 0$) is directed inward. The term $u_{r}E$ in Equation \ref{flux} reflects the photon-trapping effect. Accordingly, we define the following quantities: the radiation-diffusion luminosity ($L_{\rm rad,diff}$), representing the contribution of diffusion to the radiative luminosity; the radiation-advection luminosity ($L_{\rm rad,adv}$), characterizing the luminosity generated by radiative advection; and the trapped-radiation luminosity ($L_{\rm rad,trap}$), quantifying the luminosity generated by the photon-trapping effect. They are specified below:
\begin{equation}
    L_\text{rad,diff}(r)= \int_{0}^{\frac{\pi}{2}} 4 \pi r^2 F_{\rm r} \text{sin}\theta d\theta,
  \label{lum_diff}
\end{equation}

\begin{equation}
    L_\text{rad,adv}(r)= \int_{0}^{\frac{\pi}{2}} 4 \pi r^2 (u_{r}E+\sum_{j} u_{j}P_{rj}) \text{sin}\theta d\theta,
  \label{lum_adv}
\end{equation}
and
\begin{equation}
    L_\text{rad,trap}(r)= \int_{0}^{\frac{\pi}{2}} 4 \pi r^2 u_{r}E \text{sin}\theta d\theta.
  \label{lum_trap}
\end{equation}
The total radiative luminosity ($L_{\rm rad}$) is then given by
\begin{equation}
    L_{\rm rad}(r) = L_\text{rad,diff}(r)+L_\text{rad,adv}(r).
  \label{lum_rad}
\end{equation}
Additionally, we define the kinetic luminosity ($L_{\mathrm{kin}}$) and internal energy luminosity ($L_{\mathrm{int}}$) of the accretion flows, which are given by:
\begin{equation}
    L_\text{kin}(r)= \int_{0}^{\frac{\pi}{2}} 4 \pi r^2 u_{r} \frac{1}{2}\rho (u^2_{r}+u^2_{\theta}+u^2_{\phi}) \text{ sin}\theta d\theta,
  \label{lum_kin}
\end{equation}

\begin{equation}
    L_\text{int}(r)= \int_{0}^{\frac{\pi}{2}} 4 \pi r^2 u_{r} e \text{ sin}\theta d\theta.
  \label{lum_ini}
\end{equation}
Therefore, the total luminosity $L_{\rm tot} = L_{\rm rad} + L_{\rm kin} + L_{\rm int}$. $L_{\rm rad}$, $L_{\rm kin}$, and $L_{\rm int}$ are the three dominant forms of energy output from AGNs, and they play a central role in AGN feedback. In computing the total luminosity, we therefore retain only these three contributions and neglect all other energy terms, including gravitational potential energy. Our study focuses on winds at large distances from the central BH, where the magnitude of their gravitational potential energy is negligible. 

We first calculate the luminosities for each snapshot. To obtain smoother radial distribution curves for each luminosity, we then compute the time-averaged values over all snapshots within the final $2\times10^4\ G\dot{M}_{\rm bh}/c^3$ of the simulation. We note that the data used in Figure 1 were sampled at high cadence during the simulation. These data were generated as a diagnostic to monitor the code running, and they contain substantially more points than the snapshot outputs. The values listed in Table 2 were computed from this same series. 

It is also noted that Equation ~\ref{lum_kin} is the Newtonian expression for the kinetic luminosity, while Equation ~\ref{flux} is likewise accurate only to first order in $u/c$. Both are applicable in the non-relativistic regime; their accuracy may degrade for faster flows such as the polar outflows. To assess how such flows affect the quoted luminosities, we identify material with $u>0.3\,c$ as relativistic for the purpose of this check.  At $r=10^4\,r_{\rm s}$ we evaluate the maximum polar angle $\theta_{\max}$ of the relativistic outflows and the fractions of the total kinetic and radiation luminosities contributed by this relativistic component. The polar funnel occupied by the relativistic outflows narrows monotonically, with $\theta_{\max}$ falling from $19^\circ$ in run R1 to $1.5^\circ$ in run R5. Their contribution to the kinetic luminosity falls from $76\%$ to 28\% in over runs R1--R3, and then drops sharply to $4\%$ run R4 and $0.3\%$ in run R5. The corresponding fraction of the radiation luminosity rises from $10\%$ to $23\%$ over runs R1--R3, peaks in run R3, and then drops to $6\%$ in run R4 and $0.8\%$ in run R5. Overall, the relativistic outflows contribute appreciably to the kinetic luminosity in runs R1 and R2, but very little in runs R4 and R5. For the radiation luminosity the contribution is modest overall and makes no appreciable difference in runs R4 and R5.

\begin{figure*}
\includegraphics[width=0.45\textwidth]{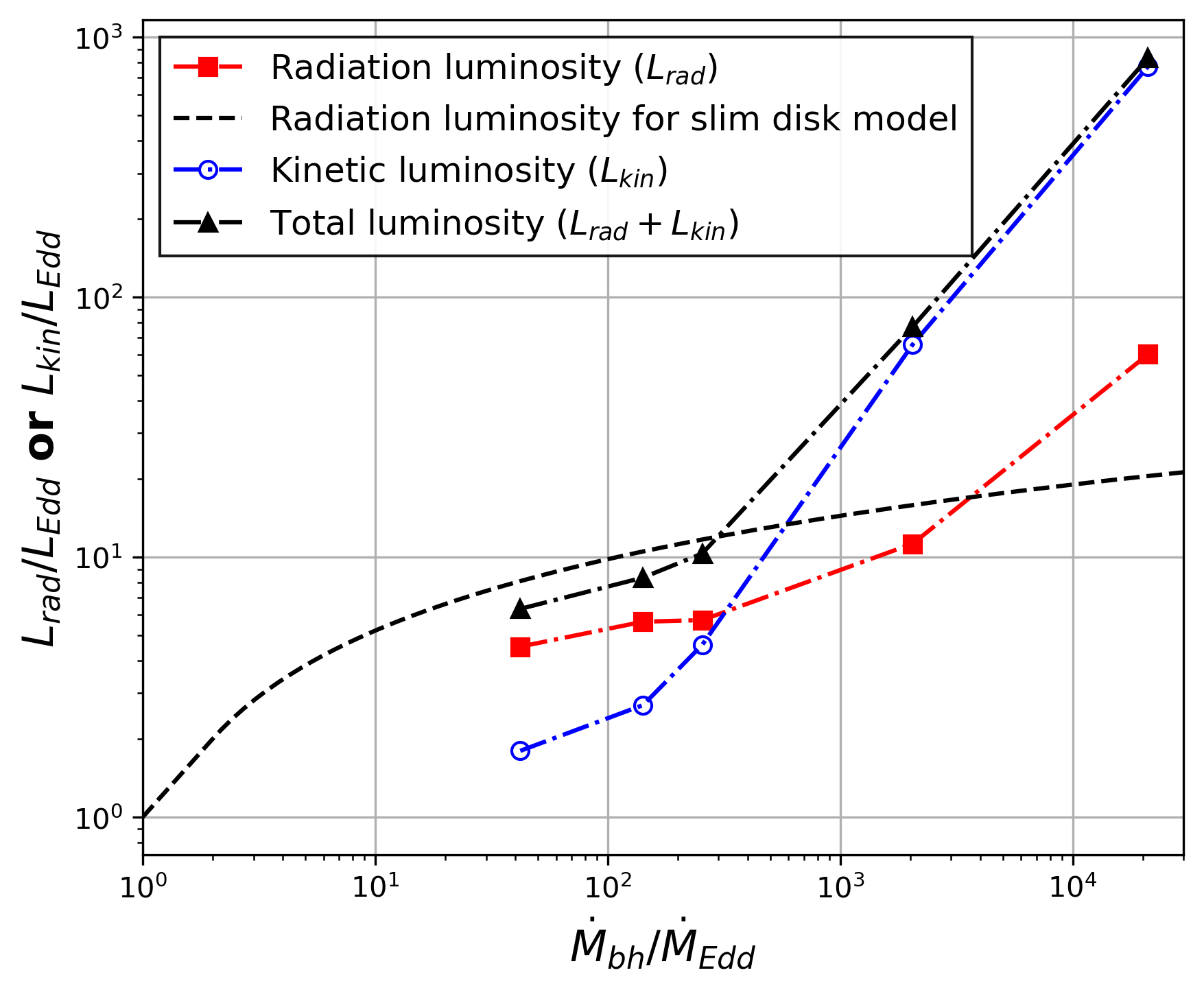}
\includegraphics[width=0.45\textwidth]{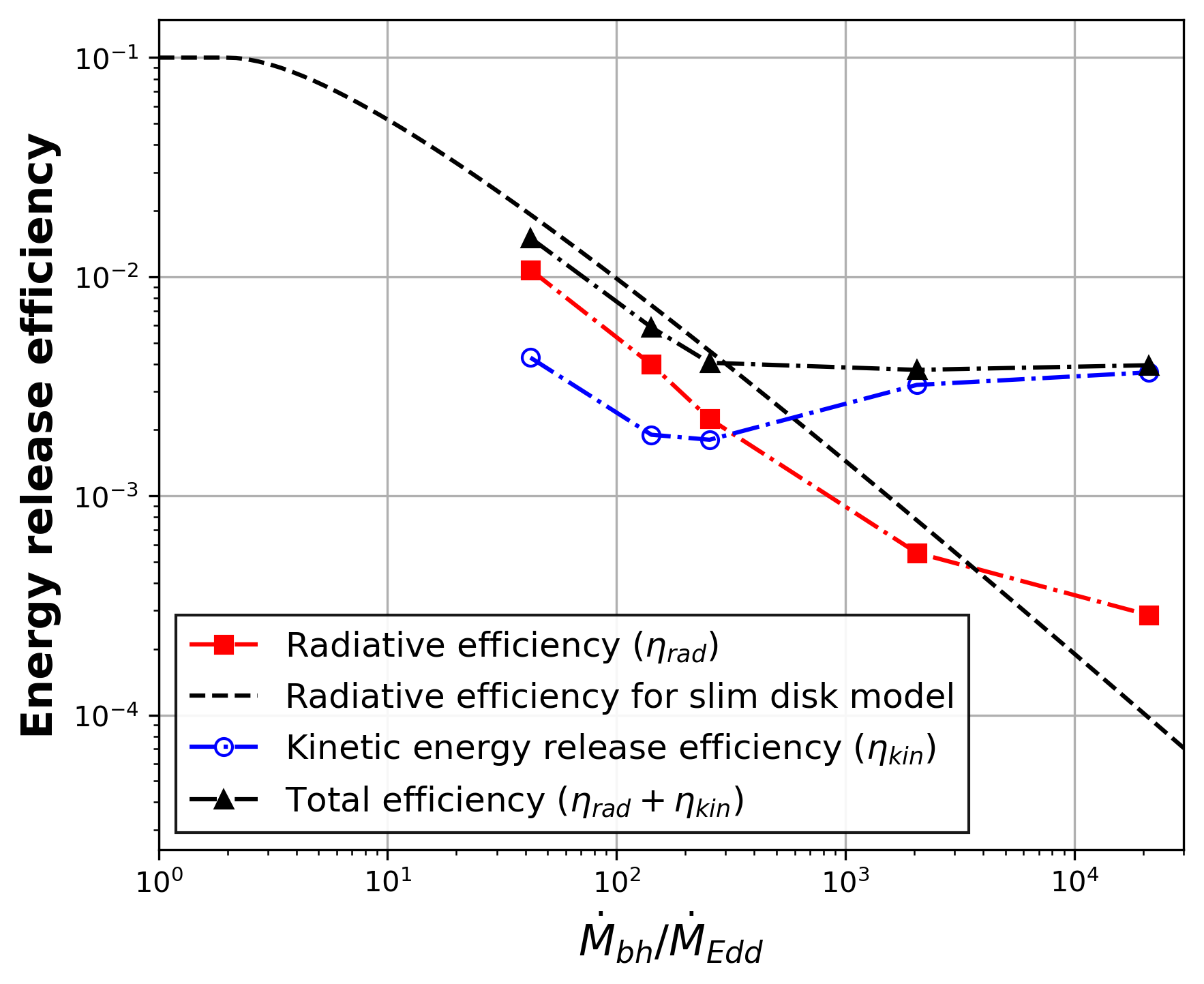}
\ \centering \caption{Dependence of luminosity (left panel) and energy release efficiency (right panel) on the BH accretion rate. A dashed line indicates the radiative luminosity predicted by the slim disk model. Hollow symbols represent kinetic luminosity or kinetic energy release efficiency, while square symbols denote radiative luminosity or radiative efficiency. Upward-pointing triangles indicate total luminosity or total energy release efficiency. }
\label{fig4_kineta}
\end{figure*}

Figure \ref{fig3_lum} presents the resulting radial distributions of these luminosities. Here, $L_{\rm tot} < 0$ denotes net inward energy transport, whereas $L_{\rm tot} > 0$ indicates net outward energy transport. From Figure \ref{fig3_lum}, it can be observed that the total luminosity gradually approaches a constant value in the region where $r > 10^2 r_{\rm s}$. In our simulations, matter is injected at approximately 100 $r_{\rm s}$, resulting in viscous heating being primarily concentrated within this radius. Most of the energy output therefore originates within \(10^2\,r_{\rm s}\); beyond this radius, the total luminosity remains approximately constant with radius. In model R5, the observed decrease in total luminosity between $10^5 r_{\rm s}$ and $10^6 r_{\rm s}$ is attributed to the fact that the majority of the outflowing material has not yet reached the vicinity of $10^6 r_{\rm s}$ (refer to the right panel in Figure \ref{fig1_R2andR5}).

In the accretion-dominated region of $r < \sim10^2\, r_{\rm s}$, Figure \ref{fig3_lum} shows that $L_\text{rad,diff} > 0$, while $L_\text{rad} < 0$. This occurs because the advective component ($L_\text{rad,adv}$), is negative within several tens of $r_{\rm s}$. The advection term is primarily attributed to the contribution of the photo-trapping term, i.e, the advection luminosity ($L_{\rm rad,adv}$) is dominated by the photo trapping luminosity ($L_{\rm rad,trap}$). 

In the outflow-dominated region where $r > 10^2\, r_{\rm s}$, the poloidal velocity dominates the kinetic luminosity, whereas the rotational velocity dominates in the accretion-dominated region, where the kinetic luminosity ($L_{\rm kin}$) exceeds the radiative luminosity ($L_{\rm rad}$). Throughout the computational domain, the internal energy luminosity is negligible compared with the other luminosities.

In the outflow-dominated region, the total energy flux is consistently directed outward, i.e, $ L_{\rm tot} > 0 $. The relative importance of the various energy fluxes varies depending on the model parameters. In all runs, the contribution of internal energy flux to the total energy flux is negligible. In runs R1 and R2, the radiative flux is the dominant contributor to the total energy flux, with the kinetic energy flux playing a secondary role. For run R1, in the range of $r \sim 65$--$290 r_{\rm s}$, the trapped-radiation luminosity is predominant within the radiative luminosity, and the trapped-radiation luminosity accounts for $\sim$60--70\% of the radiation-advection luminosity. In contrast, at radii $r > 290 r_{\rm s}$, the radiation-diffusion luminosity becomes the primary contributor. Compared to run R1, in run R2 the region where radiation-advection luminosity contributes significantly extends out to $10^3 r_{\rm s}$. Within the region $r=\sim 70$--$1.4\times10^3 r_{\rm s}$, the radiation-advection luminosity exceeds radiation-diffusion luminosity. This enhancement is primarily attributed to the photon-trapping effect in the outflows, with trapped-radiation luminosity accounting for more than 70\% of the radiation-advection luminosity. For $r > 1400 r_{\rm s}$, the radiation-diffusion luminosity becomes the dominant component of the radiative luminosity.

For run R3, the radiative luminosity remains the dominant component within the range $r \sim 60$--$4\times10^3\, r_{\rm s}$. Beyond $r > 4\times10^3\, r_{\rm s}$, the contributions of radiation and kinetic luminosity to the total luminosity become comparable. Within $r \sim 60$--$3\times10^3\, r_{\rm s}$, the radiation-advection component dominates the radiative luminosity, with the trapped-radiation luminosity accounting for more than 70\% of the radiation-advection luminosity. For $r > 3\times10^3\, r_{\rm s}$, the radiation-diffusion luminosity surpasses the radiation-advection luminosity.

In run R4, the kinetic luminosity overtakes the radiative luminosity at $r > \sim2.6 \times 10^3 r_{\rm s} $ in terms of contribution to the total luminosity. In the range of $r=\sim 60 $--$3.8 \times 10^4 r_{\rm s}$, the radiation-advection luminosity exceeds the radiation-diffusion component, but at $r > 3.8 \times 10^4 r_{\rm s}$, the radiation-diffusion luminosity becomes the primary contributor in the radiative luminosity. In the radiation-advection luminosity, the contribution of the trapped-radiation luminosity becomes increasingly significant, accounting for more than $\sim$80\%. For run R5, the relative importance of the various energy fluxes is similar to that observed in run R4. However, the photon-trapping effect is more pronounced in R5, with its influence extending further outward.

Furthermore, the prominence of the photon-trapping effect in the winds becomes more significant with higher accretion rate. This effect not only facilitates the advection of photons produced by viscous heating into the BH via inflows, but also enables the transport of photons to larger radii through winds. Consequently, the photon-trapping effect enhances the radiative efficiency, particularly under conditions of high accretion rates, such as runs R4 and R5. In run R5, the photon-trapping effect within the winds is particularly pronounced, leading to both the luminosity and radiative efficiency that exceed the predictions of the slim disk model (see Fig. \ref{fig2_eta}). This discrepancy arises because the slim disk model does not account for the photon-trapping effect in the winds.

Figure \ref{fig4_kineta} presents the relationship between the BH accretion rate and both the luminosity (left panel) and energy release efficiency (right panel). The data presented are derived from Table 2. In this context, the kinetic energy release efficiency ($\eta_{\rm kin}$) is defined as $\eta_{\rm kin}=L_{\rm kin}/(\dot{M}_{\rm bh}c^2)$, where $L_{\rm kin}$ denotes the kinetic luminosity measured at a radius that varies depending on the specific run. For runs R1–R4, this radius corresponds to the outer boundary of the computational domain. In contrast, for run R5, where not all of the gas reaches the outer boundary, the radius is set to $10^5 r_{\rm s}$. The total energy release efficiency is given by $\eta = \eta_{\rm rad} + \eta_{\rm kin}$, where the internal energy is negligible. With increasing accretion rates, when the winds propagate to larger radii, the relative contribution of kinetic luminosity in the winds to the total luminosity becomes increasingly significant, while the relative contribution of radiative luminosity correspondingly decreases. In run R1, The ratio of radiative luminosity to kinetic luminosity is 2.5:1. In contrast, in run R5, the kinetic luminosity exceeds the radiative luminosity by an order of magnitude. In other words, as the accretion rate increases, the energy flux in the winds at larger radii gradually shifts from being dominated by radiation energy to being dominated by kinetic energy. This is because, as the mass outflow rate increases, the number of photons trapped within the matter also rises. As the matter expands, these photons do work on the expanding matter, converting radiative energy into kinetic energy. This process is analogous to the expansion of a gas, in which the internal energy of the gas is transformed into its kinetic energy. This effect represents another consequence of photon trapping within the winds. 

Figure \ref{fig4_kineta} also indicates that when the BH accretion rate increases to 260 $\dot{M}_{\rm Edd}$, the total energy release efficiency no longer decreases significantly but instead approaches a constant value of approximately $3\times 10^{-3}$. In this context, as observed in runs R3--R5, the trapped-radiation luminosity within inflows is $\sim12$ times greater than that within outflows. This suggests that as the accretion rate increases further, the fraction of energy carried away by the winds through photon trapping does not continue to rise. Therefore, the fraction of kinetic energy derived from the conversion of radiative energy does not continue to increase. A similar effect has also been observed in hot accretion flows, where the total kinetic energy carried away by winds is approximately 0.1\% of $\dot{M}_{\rm bh}c^2$, and the efficiency of the kinetic energy release is independent of the BH accretion rate \citep{Yuan2015}.

\section{Discussions}

Our numerical simulations are characterized by two distinct features: (1) the computational domain in the radial direction  spans up to four to six orders of magnitude; and (2) the temporal scale extends across an order of $\sim10^5$ to $\sim10^7$ $GM_{\rm bh}/c^3$. Implementing radiation MHD simulations that encompass both features is computationally challenging. For comparison, in the tidal disruption event (TDE) simulations, Curd \cite{Curd2021} employed 160 radial grid cells covering $0.65\text{--}5\times10^4\,r_{\rm s}$ with a total runtime of $6\times10^4\,GM_{\rm bh}/c^3$. Therefore, we employ RHD simulatons in this study, which does not account for the effects of MHD. HD simulations typically employ the phenomenological $\alpha$-viscosity prescription to mimic the effects of turbulence driven by magnetorotational instability (MRI). In the MRI-induced turbulence, when the photon mean free path is much shorter than the characteristic size of turbulent eddies, vertical advective transport of radiation energy due to magnetic buoyancy becomes more significant than pure radiative diffusion, particularly near the disk mid-plane. This effect effectively enhances radiative luminosity of super-Eddington accretion flows \citep{Jiang2014}. It is not accounted for in our simulations. However, as pointed out in this paper, the photon-trapping effect within winds is also important, especially for the cases with high accretion rates. Therefore, it remains an open question which mechanism plays a more significant role in super-Eddington accretion flows of high accretion rates, which is worthy of further investigation in future studies.

For magnetized accretion flows, MRI-driven turbulence and dynamo action require a full three-dimensional (3D) treatment. In particular, magnetically arrested disks (MADs) involve essential non-axisymmetric dynamics, such as the magnetic Rayleigh–Taylor instability, which prevent the magnetic field from completely halting the infalling gas. McKinney et al. \cite{McKinney2015} demonstrated that MAD-state accretion enhances radiative efficiency; in this regime, the magnetized jet creates a low-density channel that allows radiation to escape more freely while displacing the more opaque wind. Concurrently, the magnetized wind transports radiation away from the disk. Even in the absence of magnetic fields, the assumption of axisymmetry in our model precludes genuine 3D hydrodynamic effects. In a full 3D treatment, azimuthal density inhomogeneities could modify the coupling between radiation and gas, giving rise to corresponding variations in the radiation escape channels, the wind structure, and the emergent luminosity.

Our model employs a pseudo-Newtonian potential to mimic the gravitational field of a non-rotating BH and does not include the effects of general relativity. The BH spinning can significantly enhances the radiative efficiency, while the radiative efficiency drops with the increase of the BH accretion rate \citep{Sadowski2009}. For rapidly spinning Kerr BHs, rotational energy can be extracted through the Blandford–Znajek (BZ) process. This mechanism is typically associated with the formation of magnetized jets, leading to an enhanced net energy outflow rate as a result of the BH’s spin \citep{Sadowski2014}. \cite{Sadowski2014} implemented GRRMHD simulations of accretion flows with accretion rates of $100$ and $200\, \dot{M}_{\rm Edd}$, considering both non-rotating ($a_{*} = 0.0$) and rapidly-spinning ($a_{*} = 0.9$) BH. They proposed that the radiative luminosity emitted from the accretion flows along the polar axis in the optically thin region is a major contributor to the total radiative luminosity. In higher accretion rates, general relativistic effects (spacetime curvature, spin energy extraction) and MHD processes require further investigation.

Our model does not incorporate any frequency dependence; instead, it employs gray opacities to evolve the frequency-integrated radiative energy density and flux. However, the photon-trapping effects in accretion flows are frequency-dependent. High-energy photons within the accretion flows are typically generated near the equatorial plane, while relatively low-energy photons are produced closer to the surface of the accretion flow. As a result, the trapping radii for photons of different frequencies vary. This means high-energy photons are more likely to be drawn into the BH, whereas low-energy photons have a higher chance of escaping the accretion flows. This frequency-dependent photon trapping is not captured by the gray radiation treatment adopted here, which can capture spatially dependent trapping. 

We employ FLD approximation to model radiation transport. In super-Eddington accretion flows, accretion energy is predominantly released within optically thick regions, where FLD provides a reliable approximation. Consequently, FLD efficiently captures radiative diffusion in these dense regimes, which is critical for evaluating radiative efficiency. Therefore, although alternative radiation transport methods (such as M1 closure) have been employed to simulate super-Eddington accretion flows, FLD remains well-suited for the present work. In optically thin regions, however, such as those near the photosphere and within the funnel, FLD becomes less accurate: radiation approaches the free-streaming limit and the diffusion-based closure is no longer strictly valid. This may influence radiation escape, wind acceleration, and the partition of radiative and kinetic energy.

In Appendix C, we perform a grid-resolution convergence test for run R2. The lower-resolution run yields results similar to those of the higher-resolution run R2, indicating that the spatial resolution adopted in run R2 is adequate. Although other runs have not been tested, the tests performed for model R2 are representative. However, for the highest-accretion-rate run (i.e., run R5), the computational domain spans a very large radial extent. Its grid-resolution convergence may therefore require further testing.

In Appendix D, we include an additional test to evaluate the effect of varying the injection radius. For the injected material, the radial velocity is set to zero, while the angular velocity is fixed at the Keplerian value. Consequently, changing the injection radius effectively changes the angular velocity of the injected material. In this test, the injection radius is varied from $100\,r_{\rm s}$ in run R2 to $80\,r_{\rm s}$ in run R2b. Because the reduction in the injection radius is modest, the accretion rate increases only marginally, while all other quantities remain essentially unchanged. Because the mass inflow rate decreases inward (as shown in Figure \ref{fig0_Mdot_R2}), a significant reduction in the injection radius can lead to a substantial increase in the accretion rate, when the mass injection rate is held fixed. Consequently, other properties of the winds may also change significantly. Our model is designed to cover most of the region where gravitational energy is significantly released, to the extent possible. The injected gas is assumed to have the same temperature as the gas already present in the injection region. If the injected gas was significantly hotter, it could alter the properties of the winds.

Regarding the configuration of the injection region, two competing considerations must be balanced. (1) The injection region should be as small as possible, so as to avoid disturbing the outflows (i.e., winds) launched from the accretion flow when material is injected. The interaction between the externally supplied gas and the outgoing winds may in fact constitute part of the physical feedback operating in real accretion systems (e.g., TDEs), rather than being merely a numerical artifact. However, such interactions in real systems remain poorly understood. Therefore, in order to faithfully capture the intrinsic properties of the winds, we keep this interaction to a minimum. (2) On the other hand, an excessively small injection region would impede the loading of the injected material. The injection region adopted in our model represents a compromise between these two requirements: it reduces this interaction as much as possible, although the interaction cannot be entirely eliminated.

Regarding the radial profile of the mass inflow rate, our simulations give $\dot{M}_{\rm in}\propto r^{0.2}$ for run R2 (Figure \ref{fig0_Mdot_R2}). For comparison, supercritical-disk semi-analytical models incorporating winds and radiation advection have been proposed by \cite{Lipunova1999} and \cite{Poutanen2007}, in which the mass inflow rate scales linearly with radius, i.e., $\dot{M}_{\rm in}\propto r$. The considerably smaller exponent found in our simulations indicates that the mass inflow rate decreases inward more slowly than predicted by these semi-analytical models.

In the preceding discussion, we examined several factors that could potentially influence our results. Our conclusions should therefore be interpreted within the set of assumptions and simplifications inherent in our model: the viscosity prescription, the value of viscosity parameter $\alpha$, the FLD treatment of radiation transport, the mass injection method, and other simplifying assumptions. Despite these limitations, this work contributes valuable insights into the properties of super-Eddington accretion flows in the high accretion rate regime ($\dot M > 100 \dot M_{\rm Edd}$). The standard slim disk model does not account for the effects of BH spin or magnetic fields. Our simulations employ the $\alpha$-viscosity prescription to capture the angular-momentum transport and viscosity heating driven by shear stress, while utilizing the FLD approximation to model radiative diffusion. Notably, these physical processes are also central to the standard slim-disk model. This work provides a deep theoretical understanding of the super-Eddington accretion flows in the context of the slim disk model in which both magnetic field and BH spin effects are neglected.

\section{Summary}

We have investigated the dependence of luminosity and radiative efficiency on the  accretion rate for super-Eddington accretion flows, considering BH accretion rates in the range $\dot{M}_{\rm bh}= \sim 40$--$2 \times 10^4\, \dot{M}_{\rm Edd}$. In our simulations, the accretion flow is assumed to be axisymmetric, unmagnetized, and subject to gray opacity. Additionally, we implement mass injection and incorporate the FLD approximation and the $\alpha$-viscosity prescription with $\alpha=0.1$. Our key findings are as follows:

1. When $\dot{M}_{\rm bh} <\sim 250\, \dot{M}_{\rm Edd}$, both the emergent radiative luminosity and radiative efficiency lie below the predictions of the standard slim disk model, consistent with \cite{Ohsuga2002}'s results. 

2. When $\dot{M}_{\rm bh} \approx 2,000\, \dot{M}_{\rm Edd}$, both the emergent radiation luminosity and radiative efficiency exceed the predictions given by \cite{Ohsuga2002}. When $\dot{M}_{\rm bh} >\sim 4\times 10^3\, \dot{M}_{\rm Edd}$, both the radiative luminosity and radiative efficiency exceed the predictions of the slim disk model. This discrepancy arises because the growing importance of the photon-trapping effect within the optically thick winds. The optically thick winds can trap photons and transport them beyond the photosphere before the photons escape through diffusion, thereby enhancing the effective radiative output. This effect is not captured by the slim disk model and the model developed by \cite{Ohsuga2002}. 

3. As the accretion rate increases, the dominant energy flux in the winds shifts from radiation-dominated to kinetic-energy-dominated at large radii. The internal energy of the gas can be neglected compared to its kinetic energy and radiation energy. At high accretion rates ($>260\dot{M}_{\rm Edd}$), the total energy release efficiency ($\eta\equiv(L_{\rm rad}+L_{\rm kin})/\dot{M}_{\rm bh}c^2$) asymptotically approaches a constant value of $\sim3 \times 10^{-3}$. 
 
These results highlight that the photon-trapping effect operates not only in the inflows but also critically within the outflows. Its role becomes increasingly important at extreme accretion rates, altering the expected scaling of radiative efficiency with $\dot{M}_{\rm bh}$ and challenging the simple logarithmic dependence of the slim disk model. While analytical and semi-analytical models that incorporate outflows have been valuable for understanding the dynamics of slim-disk–outflow coupling, our simulations offer a complementary view in which outflows arise self-consistently from the accretion flow. Our work provides a self-consistent description of outflow properties, which is an important ingredient in estimating radiative efficiency.

Finally, it should be noted that our quantitative results are subject to the assumptions adopted in our models, such as the viscosity prescription, the value of viscosity parameter $\alpha$, the FLD treatment of radiation transport, and other simplifying assumptions. The quantitative results presented above should be regarded as indicative rather than definitive. As discussed in Section 4, these results may vary with different treatments of radiative transfer and viscosity, or with the inclusion of additional physics, such as magnetic turbulence and buoyancy,  magnetically driven outflows, general relativistic effects, and non-gray radiation.


\begin{acknowledgments}
We thank the referee for the helpful comments and suggestions, which have greatly improved the quality of this paper. X. Yang is supported by the Natural Science Foundation of China (grant 12347101). D. Bu is supported by the Natural Science Foundation of China (grant 12673024).
\end{acknowledgments}

\appendix

\section{Numerical methods for solving RHD Equations}

An explicit-implicit finite difference scheme is employed to numerically solve Equations \ref{cont}--\ref{RadenergyEquation} and the numerical procedure is divided into four substeps.

1. We use the Virginia Hydrodynamics one (VH1) code to numerically solve the following HD equations:
\begin{equation}
\frac{\partial\rho}{\partial t}+\nabla\cdot (\rho {\bm {u}})=0,
\label{cont1}
\end{equation}

\begin{equation}
\frac{\partial (\rho {\bm {u}})}{\partial t}+\nabla\cdot(\rho {\bm {uu}}+p)=\frac{\kappa_{\rm R}}{c}{\bm {F}}-\rho\nabla\psi,
\label{monentum1}
\end{equation}

\begin{equation}
\frac{\partial e}{\partial t}+\nabla\cdot(e{\bm {u}})+p\nabla\cdot{\bm {u}}=0.
\label{energyEquation1}
\end{equation}
The VH1 code employs the piecewise parabolic method \citep{Colella1984}. In euquation \ref{monentum1}, the right-hand terms are treated as a source term and then numerically inserted to the VH1 code.

2. The advection term in the radiation energy equation (Equation \ref{RadenergyEquation}) is given by
\begin{equation}
\frac{\partial E}{\partial t}+\nabla\cdot({\bm {u}} E)=0.
\label{RadenergyAdvection}
\end{equation}
We use the three-order Runge-Kutta method to explicitly update the radiation energy density over time. The MC limiter is used to reconstruct data at interface between cells. The right (left) reconstructed values at interface is denoted using R(L) subscripts. According to Equation \ref{RadenergyAdvection}, we can give the numerical flux at interface,
\begin{equation}
{\bm {F}}_{\rm hll} = \frac{\lambda_{+}(E_{\rm L}{\bm {u}}_{\rm L})+\lambda_{-}(E_{\rm R}{\bm {u}}_{\rm R})-\lambda_{+}\lambda_{-}({\bm {E}}_{\rm R}-{\bm {E}}_{\rm L})}{\lambda_{+}+\lambda_{-}},
\label{NumericalFlux}
\end{equation}
where $\lambda_{+}=\text{max}(0,\lambda_{\rm R},\lambda_{\rm L})$, $\lambda_{-}=\text{max}(0,-\lambda_{\rm R},-\lambda_{\rm L})$, and $\lambda$ is the advection speed.

3. The gas-radiation coupling in the gas and radiation energy equations is given by

\begin{equation}
\frac{\partial e}{\partial t}= c(\kappa_{\rm P}E-\kappa_{\rm R}B),
\label{energyEquation3}
\end{equation}

\begin{equation}
\frac{\partial E}{\partial t}=-\nabla\cdot{\bm {F}} -\nabla{\bm {u}}:{\bm {P}} - c(\kappa_{\rm E}E-\kappa_{\rm R}B).
\label{RadenergyEquation3}
\end{equation}
We employ the method proposed by \cite{Kolb2013} to implicitly solve the gas-radiation coupling. Further details regarding this approach can be found in \cite{Kolb2013}.

4. In Equation \ref{monentum}, the viscous stress tensor causes the angular momentum transfer. We implicitly update the angular momentum over time. In Equation \ref{energyEquation}, the viscous heating is considered as a source term for updating the gas energy density.

\begin{figure*}
\includegraphics[width=0.5\textwidth]{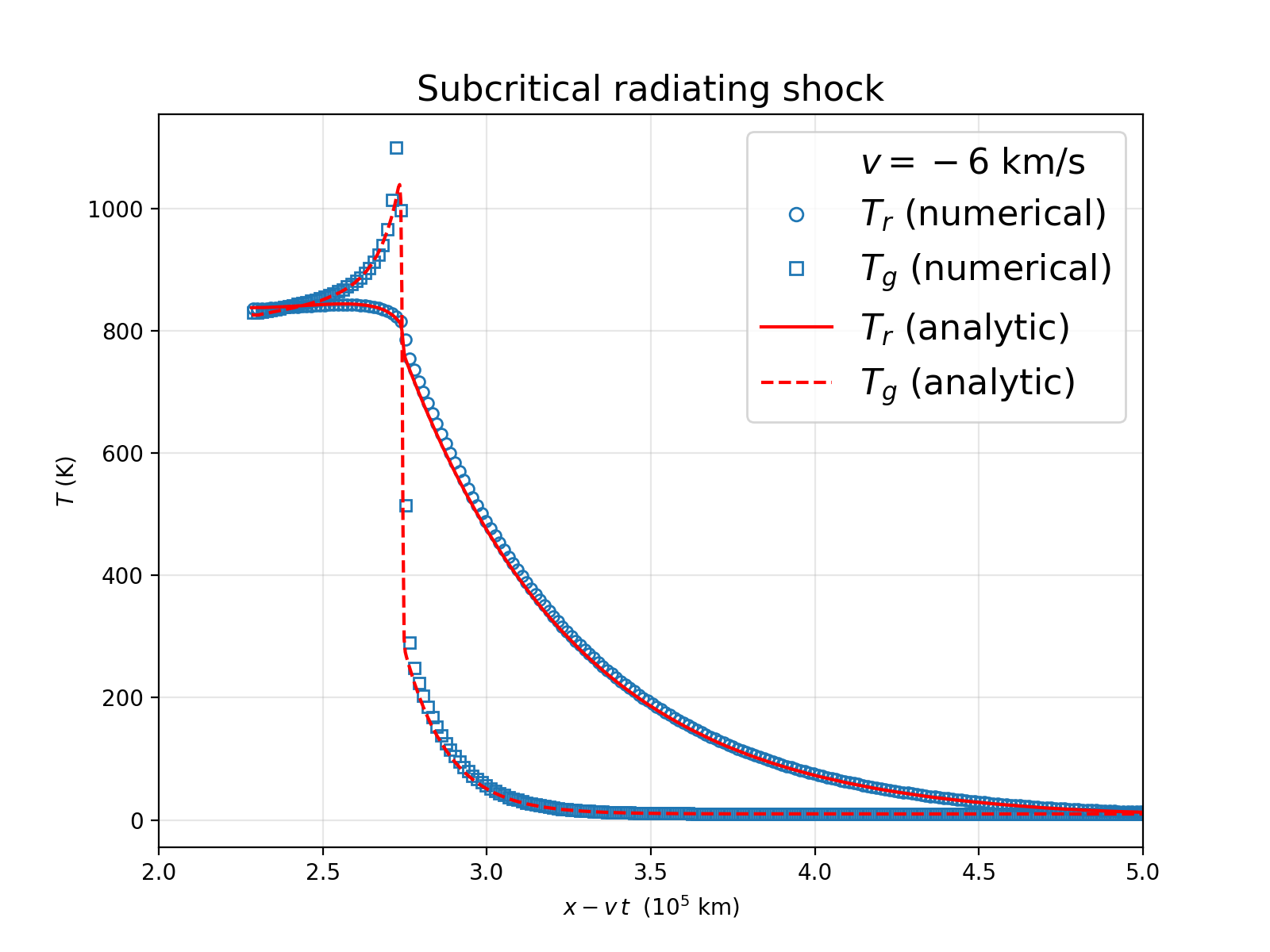}
\includegraphics[width=0.5\textwidth]{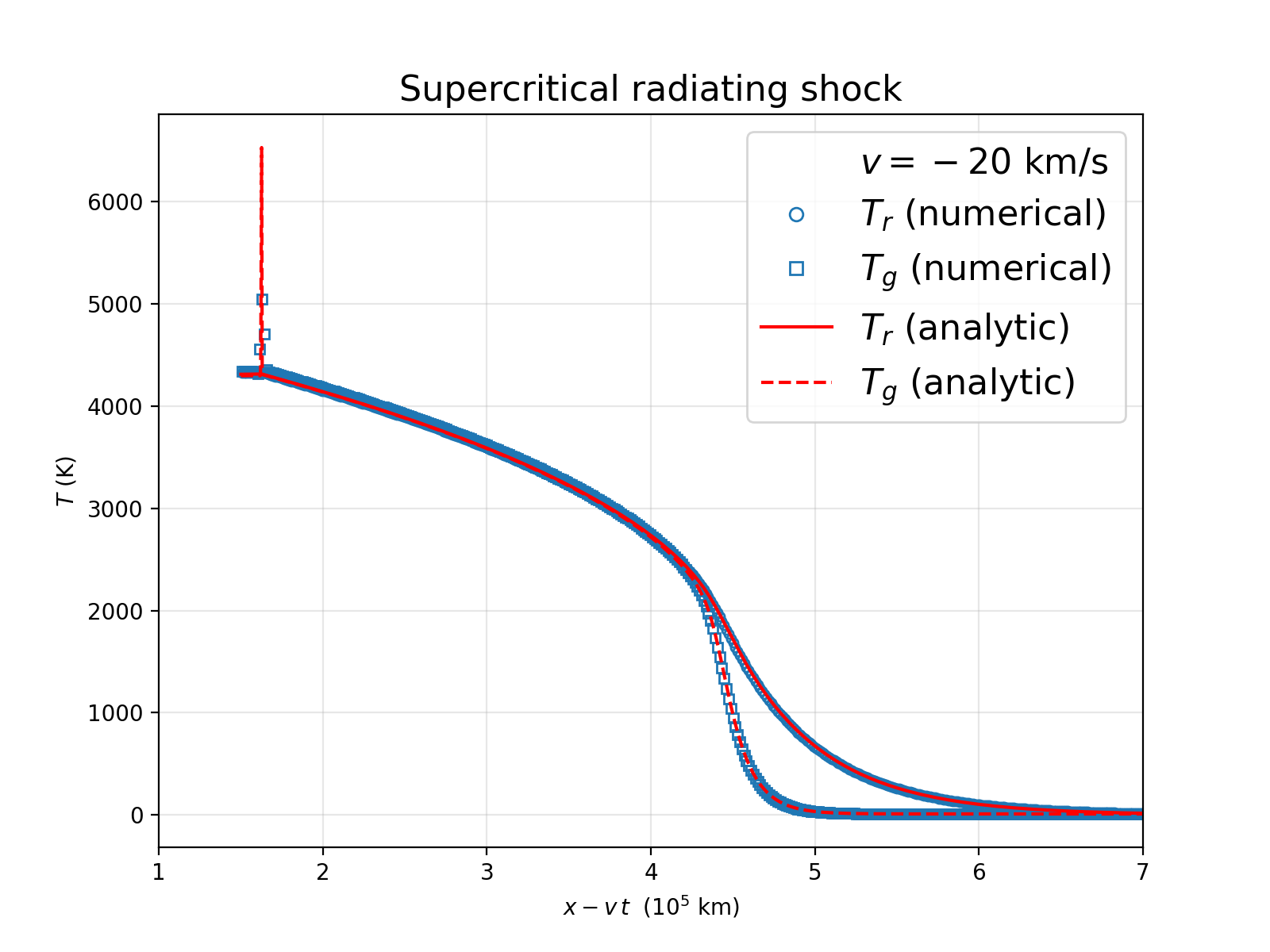}

\ \centering \caption{Profiles of gas and radiation temperatures as a function of the comoving $x$-coordinate for subcritical (left) and supercritical (right) radiating shocks. Numerical simulation results are indicated by squares (gas temperature) and diamonds (radiation temperature). For comparison, solid lines and dashed lines, taken as the “exact” solution, represent radiation and gas temperature, respectively. The subcritical shock profile is evaluated at $t = 3.8 \times 10^4\text{ s}$, and the supercritical shock profile at $t = 7.5 \times 10^3\text{ s}$.}
\label{figA1}
\end{figure*}

\section{Numerical Tests}

In this section, we present two numerical benchmarks to validate the accuracy and robustness. 

\subsection{Subcritical and Supercritical Radiating Shocks}

Radiating shocks are frequently used to benchmark radiation HD codes. In this test, a radiating fluid flows uniformly from right to left through a one-dimensional homogeneous medium until it encounters a reflective wall at the left boundary. This interaction generates a shock wave that propagates back from left to right. In simulations, the initial state is characterized by a uniform density $\rho_0 = 7.78\times10^{-10}\text{ g cm}^{-3}$ and temperature $T_0 = 10\text{ K}$. The initial radiation field is in thermal equilibrium with the gas. The computational domain, with a length of $L = 7\times10^{10}\text{ cm}$, is uniformly discretized into 512 zones. We adopt a constant opacity of $\sigma = 3.1\times10^{-10}\text{ cm}^{-1}$, a mean molecular weight of $\mu = 1$, and an adiabatic index of $\gamma = 7/5$. A reflective boundary condition is applied at the left boundary, while an outflow boundary condition is imposed at the right. Subcritical and supercritical radiating shocks are generated by applying leftward fluid velocities of $ 6\text{ km s}^{-1}$ and $20\text{ km s}^{-1}$, respectively.

Figure~\ref{figA1} show profiles of gas and radiation temperatures as a function of the comoving $x$-coordinate. The radiation temperature is defined as $T_{\rm r} = (E/a_{\rm R})^{1/4}$, where $a_{\rm R} = 4\sigma_{\rm SB}/c$ is the radiation constant. The subcritical (left panel) and supercritical (right panel) profiles are evaluated at $t = 3.8 \times 10^4\text{ s}$ and $t = 7.5 \times 10^3\text{ s}$, respectively. Numerical simulation results are indicated by squares (gas temperature) and diamonds (radiation temperature). For comparison, the dashed and solid lines represent the semi-analytical solutions for the gas and radiation temperatures, respectively. For comparison, dashed and solid lines represent the analytical solutions for the gas and radiation temperatures, respectively, obtained from \cite{commercon2011A&A...529A..35C}. In Figure~\ref{figA1}, the numerical predictions show excellent agreement with the analytical solutions.

\begin{figure}
\includegraphics[width=0.46\textwidth]{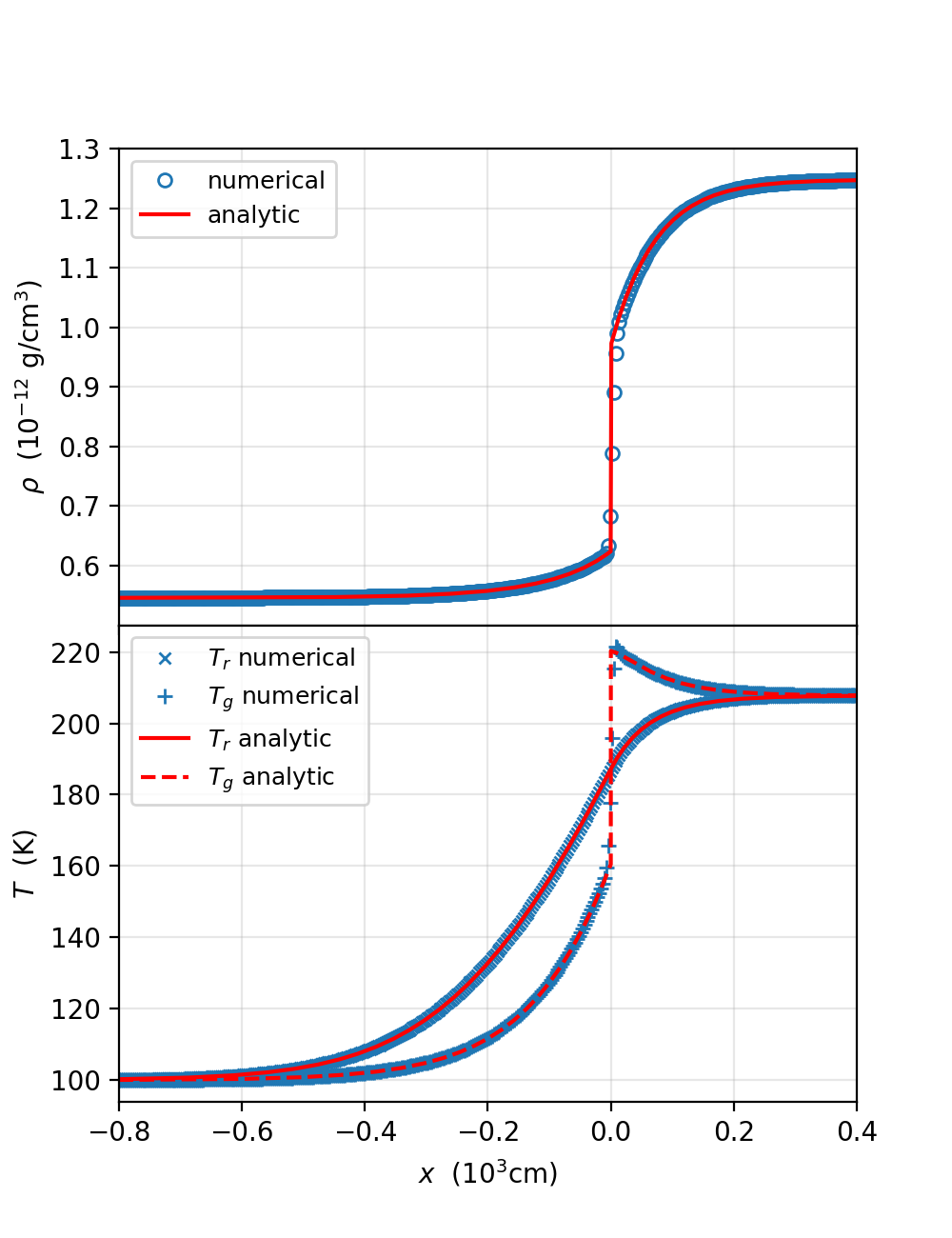}
\includegraphics[width=0.46\textwidth]{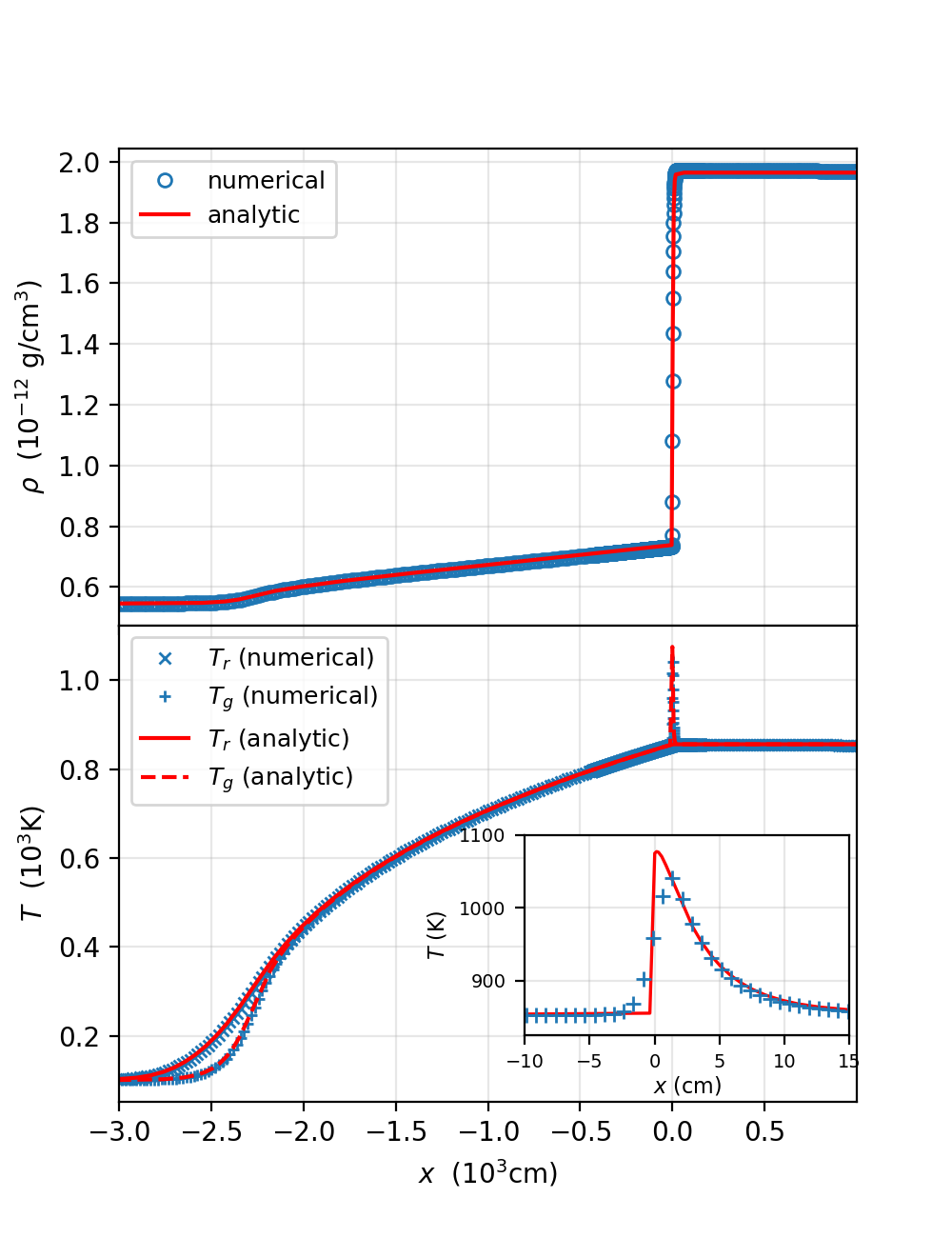}
\ \centering \caption{Density and temperature profiles for the Mach 2 subcritical shock (left) and the Mach 5 supercritical shock (right). Numerical results and analytical solutions are represented by symbols and lines, respectively. To compensate for the offset in shock position induced by the initial conditions, the numerical results for the Mach 5 subcritical shock were shifted spatially by $+7\text{ cm}$, whereas those for the Mach 5 supercritical shock were shifted by $-340\text{ cm}$.}
\label{figA2}
\end{figure}

\subsection{Radiative shocks with non-equilibrium diffusion}

\cite{Lowrie2008ShWav..18..129L} derived an exact, semi-analytic solution for radiative shocks with gray, nonequilibrium diffusion. In this section, we present numerical results for two shock of various Mach numbers $\mathcal{M}$. We simulated the $\mathcal{M}=2$  and $\mathcal{M}=5$ cases. The former is referred to as the Mach $2$ subcritical shock, while the latter is termed the Mach 5 supercritical shock. We simulate these two problems in a one-dimensional domain divided into left ($L$) and right ($R$) states, adopting the state configurations proposed by \cite{Zhang2011ApJS..196...20Z}.

For the Mach 2 shock problem, the simulation is performed in a one-dimensional domain defined by $-1000\text{ cm} < x < 500\text{ cm}$. The initial conditions are discontinuous at $x = 0$. The initial left and right states are characterized by densities of $\rho_L = 5.45887 \times 10^{-13}\text{ g cm}^{-3}$ and $\rho_R = 1.24794 \times 10^{-12}\text{ g cm}^{-3}$, temperatures of $T_L = 100\text{ K}$ and $T_R = 207.757\text{ K}$, and velocities of $u_L = 2.35435 \times 10^5\text{ cm s}^{-1}$ and $u_R = 1.02987 \times 10^5\text{ cm s}^{-1}$, respectively. The initial radiation field is in thermal equilibrium with the gas. The Planck and Rosseland mean opacities are set to $\kappa_P = 3.92664 \times 10^{-5}\text{ cm}^{-1}$ and $\chi_R = 0.848902\text{ cm}^{-1}$, respectively. According to the analytical solution of Lowrie \& Edwards (2008), we assume $\lambda = 1/3$ in this calculation. A uniform grid utilized,, setting the spatial resolution to $\Delta x = 3.0 \text{ cm}$.

For the Mach 5 shock problem, the computational domain is defined on the interval $-4000\text{ cm} < x < 2000\text{ cm}$. The initial left and right states are given by $(\rho_L, T_L, u_L) = (5.45887 \times 10^{-13}\text{ g cm}^{-3}, 100\text{ K}, 5.88588 \times 10^5\text{ cm s}^{-1})$ for the left state, and $(\rho_R, T_R, u_R) = (1.96405 \times 10^{-12}\text{ g cm}^{-3}, 855.720\text{ K}, 1.63592 \times 10^5\text{ cm s}^{-1})$ for the right state. The settings for the other parameters are identical to those of Mach 2 shock problem. A non-uniform grid is utilized, setting the spatial resolution to $\Delta x = 0.75\text{ cm}$ within the range $-100\text{ cm} < x < 500\text{ cm}$ to capture the shock front accurately.

Figure~\ref{figA2} displays the Mach 2 shock solution at $t = 0.05\text{ s}$ and the Mach 5 shock solution $t = 0.04\text{ s}$, respectively. To facilitate comparison with the semi-analytical solutions, the numerical results were spatially shifted to match the analytical shock position. Numerical results and analytical solutions are represented by symbols and lines, respectively. Overall, the numerical results show excellent agreement with the benchmark solutions.

\section{Grid-Resolution Convergence Test for Run R2}

\begin{figure*}
\includegraphics[width=0.46\textwidth]{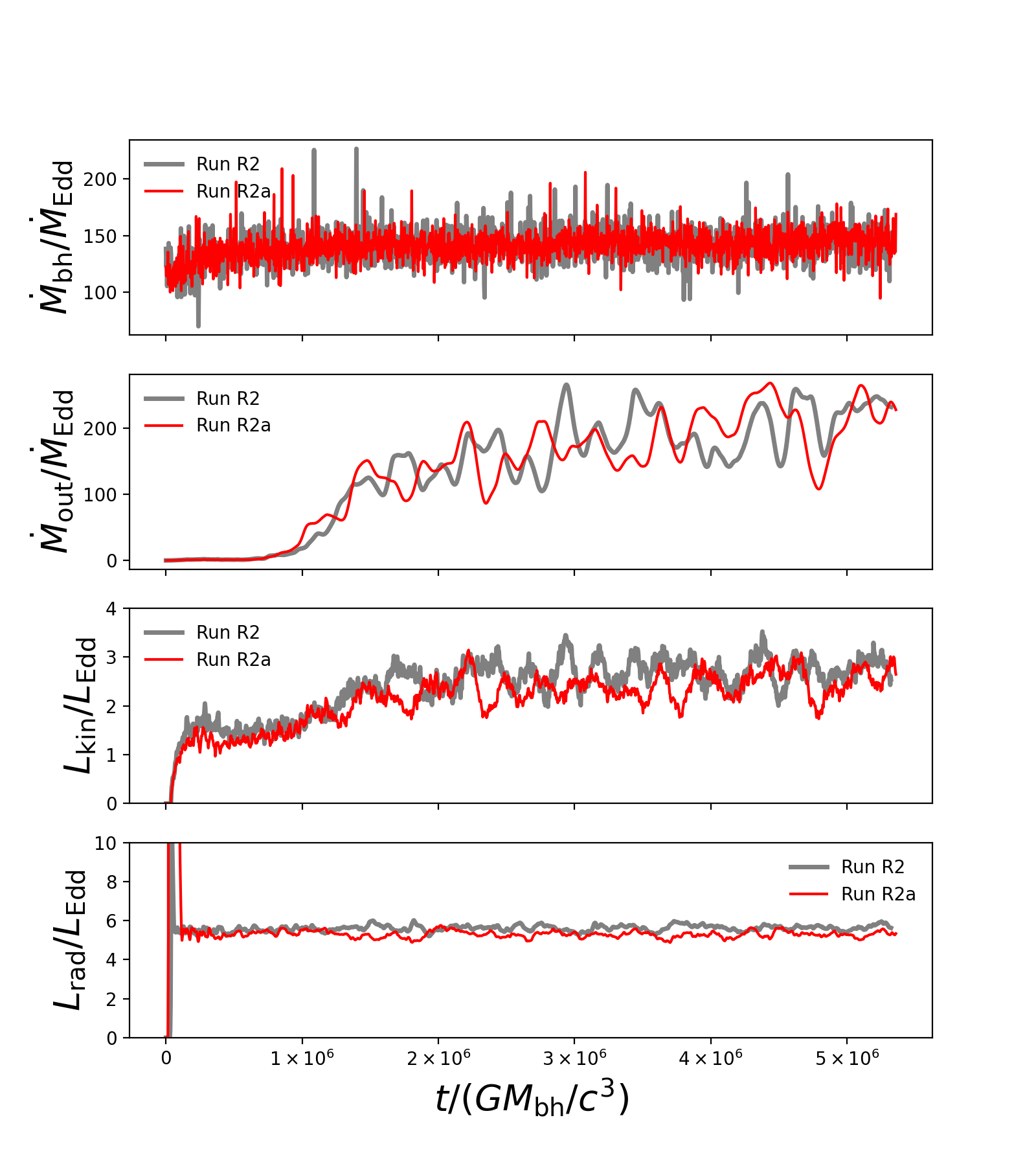}
\includegraphics[width=0.46\textwidth]{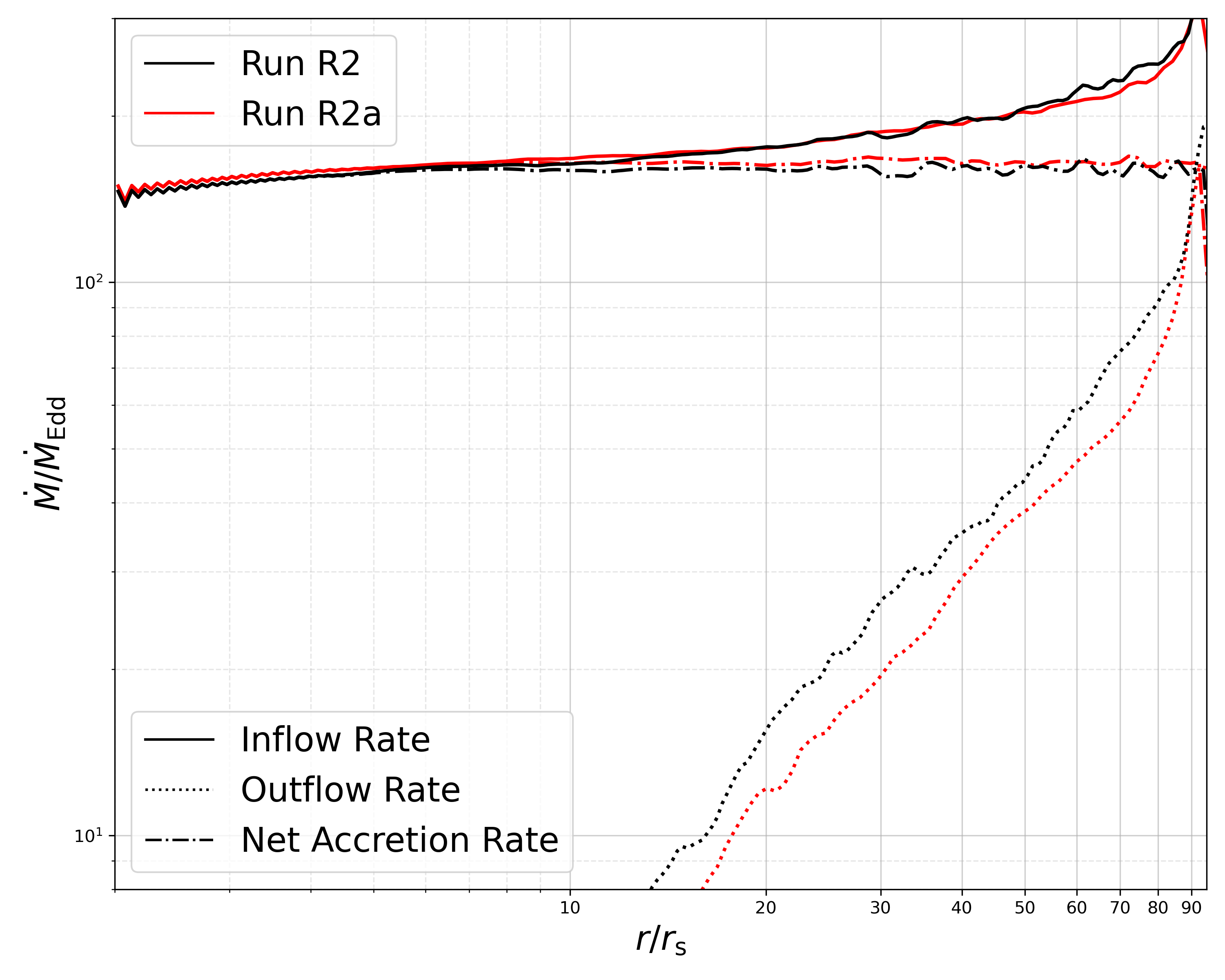}
\ \centering \caption{Temporal evolution of key physical quantities
and radial profiles of the time-averaged mass flow rates for
runs R2 and R2a. The physical quantities shown in each panel are identical to those in Figure~~\ref{fig0_Mdot_R2}.}
\label{figA3}
\end{figure*}

\begin{figure*}
\includegraphics[width=0.46\textwidth]{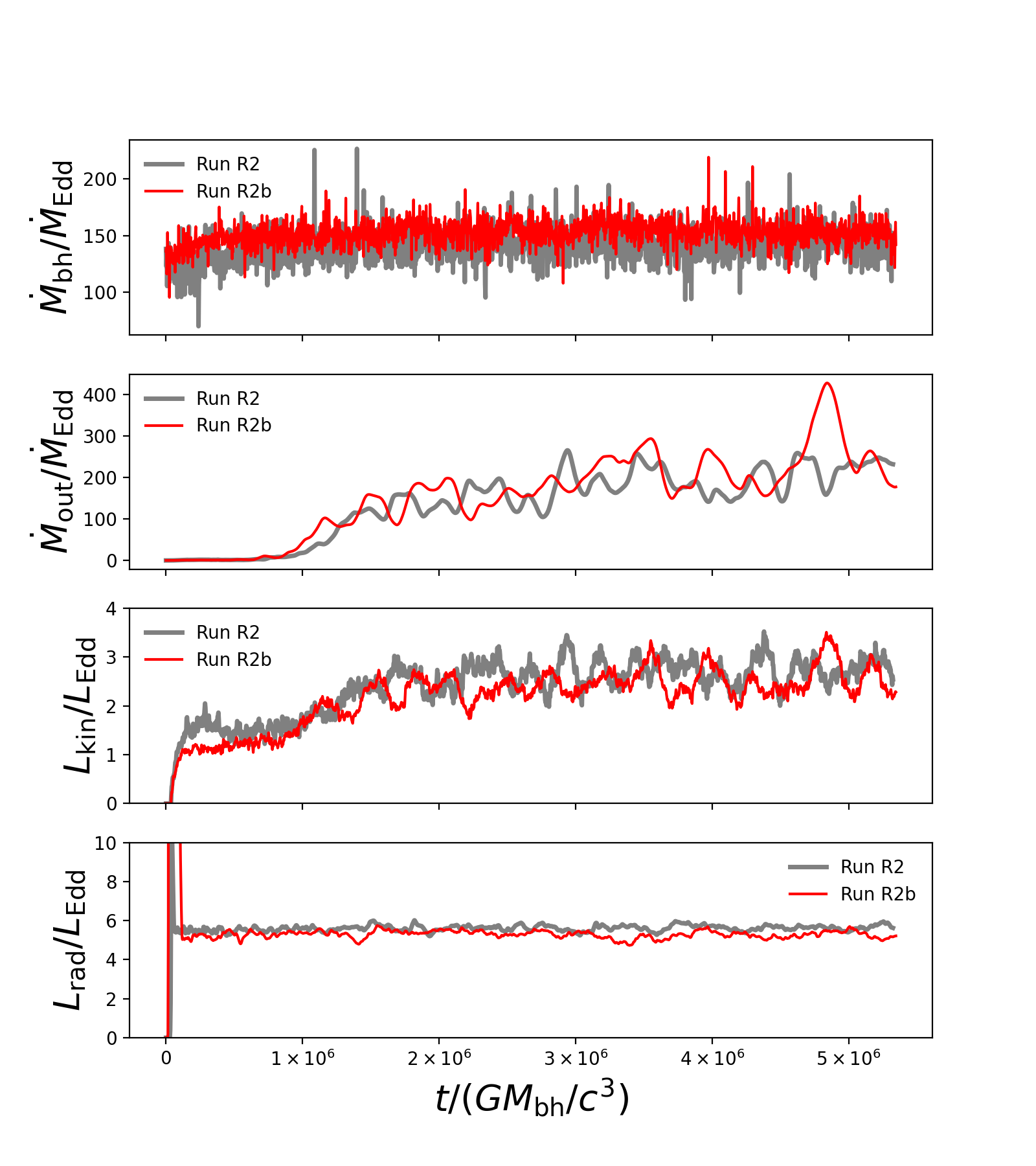}
\ \centering \caption{Temporal evolution of key physical quantities for runs R2 and R2b. The physical quantities shown in this figure are identical to those in the upper panel of Figure~~\ref{fig0_Mdot_R2}.}
\label{figA4}
\end{figure*}

To evaluate grid-resolution convergence, we selected run R2 as the benchmark, where the radial domain is resolved with 450 zones. We then compared this against a lower-resolution counterpart, run R2a, which uses 330 radial zones. Figure~\ref{figA3} compares the numerical results between Runs R2 and R2a. The temporal evolution of key physical quantities and the time-averaged mass flow rates shows nearly identical behavior across both simulations. This resolution test demonstrates consistency between the two radial resolutions for run R2, rather than establishing convergence for all runs.

\section{Effect of injection radius}

In runs R1–R5, gas with Keplerian angular momentum is injected at a radius of $r = 100\,r_{\rm s}$. Here, we selected run R2 as a benchmark to compare against a lower-angular-momentum counterpart, run R2b, where the gas has lower angular momentum achieved by decreasing the injection radius. Run R2b employs the same grid resolution as Run R2a. In run R2b, the inject radius is set to $r = 80\,r_{\rm s}$. Figure~\ref{figA4} compares the numerical results between Runs R2 and R2b. As shown in Figure~\ref{figA4}, the temporal evolution of key physical quantities is nearly identical in both runs. However, run R2b exhibits a slightly higher net accretion rate. This is consistent with with expectations. Because the mass inflow rate decreases inward, reducing the injection radius at a fixed injection rate increases the net accretion rate onto the central object. As the decrease in the injection radius is minor, the accretion rate rises only marginally, and the other quantities remain essentially unchanged.

\bibliography{ref}{}
\bibliographystyle{aasjournalv7}



\end{document}